\documentclass[11pt,letterpaper]{article}
\usepackage[margin=1in]{geometry}
\usepackage[T1]{fontenc}
\usepackage{lmodern,mathtools,amssymb,amsthm,microtype}
\usepackage[hidelinks]{hyperref}
\hypersetup{pdftitle={How Much Initial Randomness Does Paging Need?},pdfauthor={Ruiqing Yan, Ting Gan}}
\pdftrailerid{}
\title{How Much Initial Randomness Does Paging Need?}
\author{Ruiqing Yan \qquad Ting Gan\\[3pt]
  \normalsize School of Computer Science, Wuhan University}
\date{}
\newtheorem{theorem}{Theorem}[section]
\newtheorem{lemma}[theorem]{Lemma}
\newtheorem{proposition}[theorem]{Proposition}

\AddToHook{env/thebibliography/begin}{\small}
\newcommand{\E}{\mathbb E}
\newcommand{\OPT}{\operatorname{OPT}}
\newcommand{\ind}{\mathbf{1}}

\begin{document}
\maketitle
\begin{abstract}
A randomized paging algorithm draws a deterministic policy before
the first request and follows it throughout. For a cache of size $K$,
how large must the support of this distribution be to attain the
optimal competitive ratio $H_K$ against an oblivious adversary?
With $b$ equally likely labels, each specifying a policy, the best
ratio is $b^{-1}\sum_{j=1}^K\lceil b/j\rceil$. Thus $O(K\log K)$
labels suffice for $H_K+O(1/\log K)$, but exact optimality requires
a multiple of $L_K=\operatorname{lcm}(1,\ldots,K)=\exp((1+o(1))K)$
labels. With arbitrary probabilities, the minimum support satisfies
\[
 (2-o(1))K^2\frac{\log K}{\log\log K}
       \le S(K)\le K^{2+o(1)}.
\]
Up to constant factors, $S(K)/K$ is the minimum length of a list
representing prescribed increments by disjoint sums. We use entropy for the lower bound and integer
linear forms for the upper bound.

If the probabilities of distinct policies take at most $r$ positive
values, one can attain $H_K$ with support $K^{2+o(1)}$ if and only
if $r/\pi(K)\to\infty$, where $\pi(K)$ counts primes up to $K$.
For $r\sim c\pi(K)$ with fixed $c>0$, the minimum support is
$K^{2+f(c)+o(1)}$, where $f(c)=1/c-1/2$ for $c\le1$ and
$f(c)=1/(2c)$ for $c\ge1$. For fixed $r$ it is
$\Theta_r(K^{1-1/r}L_K^{1/r})$. For $r=2$ the minimum divided
by $\sqrt{K L_K}$ has liminf $2\sqrt2$ and a strictly larger limsup. These results hold on
every universe of at least $K+1$ pages.
\end{abstract}

\section{Introduction}

For a cache of size $K$, the optimal competitive ratio for
randomized paging against an oblivious adversary is
$H_K=\sum_{j=1}^K 1/j$. The lower bound of Fiat, Karp, Luby,
McGeoch, Sleator, and Young~\cite{Fiat1991} and the Partition
algorithm of McGeoch and Sleator~\cite{McGeochSleator1989}
establish this value. We ask how many deterministic policies
are needed to attain it.

We consider an algorithm that chooses one policy from a
finite distribution before the first request and follows it
for the entire sequence. The adversary knows the distribution but
cannot observe the draw. We allow the usual additive constant,
independent of the request sequence. The cost of exact optimality
is already apparent for a uniform draw.

With $b$ equally likely labels, each naming a policy, we
prove that the best competitive ratio is
\[
    E_b^{\rm pg}=\frac1b\sum_{j=1}^K\left\lceil b/j\right\rceil,
    \qquad 0\le E_b^{\rm pg}-H_K<\frac{K-1}{b}
    \quad(K\ge2).
\]
Thus $\lceil K\log K\rceil$ labels suffice to come within
$1/\log K$ of the optimum. The optimal ratio equals the harmonic bound
if and only if $b$ is a multiple of
$L_K=\operatorname{lcm}(1,\ldots,K)$, as shown in
Theorem~\ref{th:paging}. Since
$\log L_K\sim K$ by the prime number theorem, exact optimality
requires exponentially many equally likely labels. With unequal
probabilities, a nearly quadratic number of policies suffices.

\subsection{Results}

Let $S(K)$ be the least number of distinct policies needed
to attain $H_K$. When comparing page universes, we write $S(K;X)$ for a universe
$X$ and $S(K;K+1)$ for one with exactly $K+1$ pages.
All the bounds below are uniform over $|X|\ge K+1$, including
infinite universes. Logarithms are natural unless a base is
specified.

\begin{theorem}[Minimum support]\label{th:main-support}
The minimum support is superquadratic and satisfies
\begin{equation}\label{eq:main-gap}
 (2-o(1))\frac{\log K}{\log\log K}
       \le \frac{S(K)}{K^2}\le
       2^{O(\sqrt{\log K}\log\log K)} .
\end{equation}
Moreover $S(K;X)=S(K;K+1)+O(K^2)$. One can attain $H_K$
with asymptotically minimum support using $2\log_2 K+O(1)$
fair bits in expectation, optimal up to an additive constant.
\end{theorem}

The growth rate of the factor above $K^2$ remains open.
Sections~\ref{sec:transfer}--\ref{sec:static} prove the theorem.
Theorem~\ref{th:window} gives a more precise lower bound.
Appendix~\ref{sec:projective} sharpens the upper bound to
$2^{\sqrt m(\frac12\log_2m-0.079)}$ for $m=\log_2 K$
and all sufficiently large $K$.

We count independent fair bits used to select the policy
before the first request. The expected number of bits can be finite
even when the worst case is unbounded. For example, $L_{10}=2520$.
The uniform draw on these labels takes fewer than sixteen
fair bits on average by the sampler in Section~\ref{sec:transfer}.
A bounded sampler could be padded to a draw with a power
of two labels, and no power of two is divisible by $2520$.

\paragraph{How many probabilities are needed?}
Several policies may have the same probability. Let $S_r(K)$
be the minimum support if the distribution on distinct
policies takes at most $r$ different positive values. Thus
$S_1(K)=L_K$ and $S_\infty(K)=S(K)$. The budget $r$ counts
values in a distribution, independently of how it is sampled.

\begin{theorem}[Probability budget]\label{th:main-values}
Writing $\pi(K)$ for the prime counting function, we have
\[
                 S_r(K)=K^{2+o(1)}
             \quad\Longleftrightarrow\quad
                 r/\pi(K)\longrightarrow\infty .
\]
More precisely, for $g=r/\pi(K)$ and uniformly over integers
$1\le r\le\pi(K)(\log K)^{1/10}$,
\begin{equation}\label{eq:main-slope}
           \log\frac{S_r(K)}{K^2}
           \sim\frac Kr\left(1-\frac{\min(g,1)}{2}\right).
\end{equation}
\end{theorem}

At $r=\pi(K)$ this gives $S_r(K)=K^{5/2+o(1)}$.
The two regimes arise because a determinant in the lower
bound has at most one independent representative for each
large prime and at most $r$ independent rows in all. After column scaling,
replacing each selected representative by the mean of the short
rows at its step preserves the determinant. This saves
$\frac12\log K+O(1)$ per representative in the logarithm of
the upper bound. Section~\ref{sec:palette}
gives the argument and a matching construction.

\begin{theorem}[Fixed budgets]\label{th:main-fixed}
For each fixed positive integer $r$,
\[
                S_r(K)=\Theta_r\big(K^{1-1/r}L_K^{1/r}\big).
\]
For $c_K=S_2(K)/\sqrt{K L_K}$ we have, unconditionally,
\[
        \liminf c_K=2\sqrt2
          \quad<\quad 2\sqrt{7/3}\le\limsup c_K\le2\sqrt{8/3}.
\]
\end{theorem}

For fixed $r$, Theorem~\ref{th:fixed} recovers the polynomial
factor in $S_r(K)$ that \eqref{eq:main-slope} cannot detect.
For $r=2$, any strict improvement in the upper bound on
$\limsup c_K$ would imply the quantitative lower bound in
Theorem~\ref{th:oscillation} on the number of primes $p$
for which $2p-1$ or $2p+1$ is prime.

\subsection{Why disjoint sums arise}

On a universe of $K+1$ pages, each cache has one missing
page, its \emph{hole}. Track all policies at once, placing
each policy's probability on its hole. By requesting previously
seen pages that still carry positive hole mass, an adversary
can confine all holes to the pages that have yet to be
requested in a phase. Exact optimality implies that the seed
distribution admits a balanced deletion tree. In this tree
each of the $j$ surviving pages carries mass $1/j$. The tree
comes from a finite relaxation of the paging game. An actual
policy can behave differently on a finite prefix.

Deleting any one page in the tree splits the policies on it
into $j-1$ groups, each of mass
\[
                         d_j=\frac1{j-1}-\frac1j .
\]
Policies whose holes survive the deletion keep those holes.
For example, at $j=4$ the deleted page must give each
survivor mass $1/12$. At $j=3$ any of those survivors
could be next, and its full mass must now split into two
groups of mass $1/6$. Earlier transfers must leave all
three of these options open.

The individual policy weights on the final surviving page form a list
that supplies many disjoint sums of each $d_j$. Let $D_K$
be the minimum length of a positive list supplying $j-1$
such sums for each $K/2<j\le K$. Let $D_K^\pm$ also allow
arbitrary real entries and a sign on each summand. Both
versions allow the same entry to be reused at different sizes,
with no requirement that the choices arise from a single
history of deletions. Enforcing this consistency costs only
an absolute factor. We prove
\[
             S(K)\asymp K D_K\asymp K D_K^\pm
                \qquad\text{(Theorem~\ref{th:static}).}
\]

To serve smaller sizes, we add increments that telescope.
Several sums may then request the same entry, so we arrange
extra copies and auxiliary sums to serve them simultaneously.
To turn signed sums into a probability distribution we first
match the required loads modulo one. This lets us replace
negative entries by positive representatives. Integer weights
supply the remaining mass. On larger universes each policy
can have its own list of available pages. We assign these
integer weights without moving any hole still on its list.
The construction adds only $O(K^2)$ policies when extending
a minimum tree from $K+1$ pages.

\paragraph{Unrestricted support.}
For the lower bound we put a sparse random sign on each
position in a surviving list. We pair sign patterns whose sums differ
by exactly $d_j$. Each pattern needs nonzero signs on only
about half the entries of the group. Distinct prime divisors of the
denominators let us sum the resulting entropy lower bounds.
For the upper bound we encode the increments by integer
linear forms on a finite vector space. Summing along a coset
cancels every input except the one we want. A sequence of
linear tests separates points on a sphere, roughly squaring
a normalized radius at each step. This gives a short proof
of the upper bound in \eqref{eq:main-gap}. The sharper construction uses one representative per
one-dimensional subspace. Storing both signs gives ordinary
disjoint sums for each input.

\paragraph{Few probability values.}
A short list can still contain too many distinct values.
We therefore construct a table with few auxiliary entries.
A large coefficient on an original input can require many
copies of its probability. Cutting a tensor product
of Fourier matrices at selected intermediate indices keeps
those coefficients below $K^{1/2+o(1)}$ while limiting the
number of auxiliary entries read. We store binary multiples of
auxiliary forms to handle their larger coefficients. This gives the half logarithm
in the upper bound of \eqref{eq:main-slope}. To use fewer
values than primes, we also pack several prime denominators
into a smaller number of entries using short vectors of an
integer lattice. For fixed $r$, divisibility between transfers
at different sizes yields the finer support bound.

\subsection{Related work}

Komm and Kr\'alovi\v{c} \cite[Theorem~3.2]{KommKralovic2011}
showed that $O(\log K)$ fair bits suffice for an
$O(\log K)$ competitive ratio. Their guarantee for a
uniform draw on a power of two $b<K$ is
$3\log_2 b+2(K+1)/b+1$. Our exact formula applies to
every integer $b$ and shows why a bounded number of fair
bits cannot attain $H_K$ when $K\ge3$. The comparison between
expected sampling cost and entropy is classical
\cite{KnuthYao1976}.

Cosson and Massouli\'e \cite{CossonMassoulie2024} track
several deterministic policies together for metrical task
systems. For $K+1$ pages we specialize the rounding in their proof
of Theorem~3.1 to the distribution of the missing page in
Partition. The rounded masses are bounded coordinatewise
by $1+\epsilon$ times the original masses, so the requested
page still has zero mass after service. The movement bound
and their Proposition~2.2 then give $H_K+O(1/\log K)$ with
$O(K^2\log^2 K)$ uniform labels for $\epsilon=1/\log^2 K$.
Proactive evictions can be delayed until a miss by the cache
comparison in Section~\ref{sec:attainment}. Our uniform
formula gives the same accuracy with
$O(K\log K)$ labels on every page universe. Coester and
Cosson \cite[Propositions~5--6]{CoesterCosson2026}
discretize a fractional $K$-server strategy with
$m\ge2K^2+K$ equal labels at constant multiplicative loss
on hierarchically separated trees with separation greater
than five. Their work addresses polynomial running time and
more general metrics. We put no restriction on computation
or memory.

Many disjoint recoveries of any single input are the defining
requirement of PIR codes \cite{AsiYaakobi2017}. Lifted
multiplicity codes \cite{Holzbaur2021} give such recoveries
over finite fields. Our test vectors are related to matching
vector codes and large-modulus constructions
\cite{DGY2011,Yuan2012,DvirHu2013}. Instead of a single
orthogonality test per input, we use a subspace of tests.
Every other input functional must be nonzero on that subspace. The construction for a restricted number of
probability values instead uses Fourier nonrigidity
\cite{DvirLiu2020,Alman2021,Kivva2021,Xie2022} with control
of coefficient sizes.

Local correction also gives many ways to read one symbol.
Kopparty, Meir, Ron-Zewi, and Saraf~\cite{KMRS2015}
construct binary codes of any fixed rate below one with
subpolynomial query complexity. Yankovitz~\cite{Yankovitz2025}
obtains constant-rate locally decodable codes over large
alphabets with polylogarithmic query complexity and a stronger
guarantee of block-wise local correction. Other constructions
use low-degree polynomials
over abelian groups~\cite{ABPSS2024} or a constant number of
queries over the reals~\cite{Dvir2026}. Stade~\cite[Theorem~2]{Stade2026}
encodes $n$ elements of an arbitrary abelian group on the
$(5n)^n$ points of the grid $\{0,\ldots,5n-1\}^n$ and gives
a three-query local corrector.

Our two constructions impose different arithmetic conditions.
For unrestricted paging we construct a list of $k^{1+o(1)}$
integer linear forms in $k$ inputs over any abelian group.
For each input there are $k$ pairwise disjoint sets of positions,
each of size at most $k^{o(1)}$, whose entries sum to that input
(Theorem~\ref{th:projective}). For bounded
probability budgets we need exact identities over the rationals
with few auxiliary forms, a small common denominator after
decoding, and bounds on both integer coefficients and repeated
reads. These requirements do not follow from a bound on query
complexity alone. We allow the number of summands to grow,
and our recovery guarantees do not imply correction of a
constant fraction of errors.

The symbols $\lesssim$ and $\asymp$ suppress absolute
constant factors unless indicated otherwise.

\section{What exact optimality forces}\label{sec:paging}

We consider demand paging with cache size $K\ge2$ on any
universe of at least $K+1$ pages. All policies start with
the same full cache. A hit leaves the cache unchanged. A miss
costs one fault and replaces one cached page by the requested
page.

A \emph{roster} assigns a deterministic policy to each label
and a probability to each label. Several labels may specify
the same policy. The algorithm draws one label before the
first request. A ratio is feasible if, for every finite request
sequence, the expected number of faults is at most that ratio
times the offline minimum plus a finite constant independent
of the sequence. We call the infimum of feasible ratios the
\emph{competitive infimum}. Write $E^{\rm pg}_b$ for the infimum
over rosters with $b$ equally likely labels. Each policy
may simulate the full roster using its public rules and
the request history. The adversary knows these rules and
weights but never observes the label.

Two policies are identical if they produce the same cache contents
after every finite request history. Instructions ignored on hits
do not distinguish policies. The support of a law counts distinct policies, after adding
the masses of all labels that specify the same policy.
Write $S(K)$ for the minimum support at competitive infimum
$H_K$, and $S_r(K)$ when the law on distinct policies uses
at most $r$ different positive probabilities. The page universe
$X$ is arbitrary with $|X|\ge K+1$. We write $S(K;X)$ only when comparing
universes. Policies can depend on the entire request history.
We impose no bounds on preprocessing, storage or computation
per request.

\begin{theorem}\label{th:paging}
For every integer $b\ge1$ the optimal ratio with $b$ equally
likely labels is
\[
            E^{\rm pg}_b=\frac1b\sum_{j=1}^K
                         \left\lceil\frac bj\right\rceil .
\]
In particular $H_K$ is attainable if and only if $L_K\mid b$.
\end{theorem}

\subsection{Attaining the optimum under a finite budget}
\label{sec:attainment}

The word \emph{infimum} allows the additive constant to
grow as the ratio improves. The following observation lets us
work at the optimum itself, even on an infinite universe.

\begin{lemma}\label{lem:attainment}
Fix $b$ and a nonempty closed set of allowed weight vectors
in the probability simplex on $b$ labels. If $\rho$ is the
infimum of feasible ratios over these rosters, some such
roster satisfies, for every finite word $\sigma$,
\[
              \E A(\sigma)\le \rho\OPT(\sigma)+(1+\rho)K .
\]
\end{lemma}
\begin{proof}
From any full cache one can follow a policy started in
a different full cache at a cost of at most $K$ extra faults.
Simulate the policy and, on a real miss, evict a page absent
from the updated simulated cache. The number of real pages
absent from the simulated cache drops by one on a real miss
and simulated hit, increases by at most one in the opposite
case, and never increases if both miss or both hit. The same
comparison holds for offline paths.

Fix a feasible ratio $\alpha$, a roster attaining it with
some finite allowance, and $\varepsilon>0$. Suppose no allowed
roster works at $\alpha$ with allowance $(1+\alpha)K+\varepsilon$.
After any public history, start a new roster in the original
cache, with the same weights, following the continuation of
each policy by the comparison above. A word $u$ violating
the proposed bound for this new roster costs the original
continuation more than
$\alpha\OPT(u)+\alpha K+\varepsilon$ in expectation.
Concatenate $n$ such words. The sequence can be fixed before
the draw since each choice uses only the public history.
Offline pays at most the sum of the individual optima plus
$nK$, by the same comparison. The original allowance must then
exceed $n\varepsilon$ for every $n$, a contradiction.

Number the cache slots. A policy specifies a slot for every
nonempty finite request history, ignored on hits. The product
of these finite discrete choice spaces over all histories and
labels, together with the allowed weights, is compact by
Tychonoff's theorem. The cost on each finite word is continuous.
As $\alpha$ decreases to $\rho$ and $\varepsilon$ to zero,
the resulting nonempty closed sets of rosters are nested.
Any point in their intersection proves the lemma.
\end{proof}

\paragraph{Making the policies distinct.}
The set of weight vectors with at most $r$ different positive
coordinates is closed, since any $r+1$ distinct positive
coordinates stay distinct and positive in a neighborhood.
Merging identical policies could create new values. Instead,
drop zero weights and give the remaining labels distinct binary
strings of a common length $R$. On request $i\le R$, do nothing
on a hit and on a miss use bit $i$ to choose between two cache
slots. For any two labels we can force common misses until and
including their first differing bit, using $K+1$ pages. Their
policies therefore differ. After the prefix follow the intended
policy from its prescribed starting cache on the suffix.
The cache comparison for this simulation and for the offline
benchmark increases the allowance by at most $R+(1+\rho)K$.
This argument uses the additive constant.

Consequently, for fixed finite upper bounds on support and on the number of
positive probability values,
the best ratio over all policies is attainable. The definitions
of $S(K)$ and $S_r(K)$ are unchanged if we require feasibility
at $H_K$ itself. The roster attaining the optimum may differ
from the one whose competitive infimum was given.

\subsection{A lower bound on \texorpdfstring{$K+1$}{K+1} pages}
Restrict to the initial cache and one further page. A cache is
described by its unique missing page, called its hole. Start a
phase with all holes at one page and request it. This costs one.
There are now $K$ survivors, the pages not yet requested in this
phase. With $j$ survivors, $K\ge j\ge2$, request a survivor carrying
the largest mass of holes. Remove it from the survivor set.
Ignore zero-weight labels. Repeatedly request a nonsurvivor
carrying positive hole mass until all holes are again on survivors. The public roster and the history determine
these requests, so the whole word can be fixed in advance.
If clearing never ends, each further request costs at least the
smallest positive label mass, while a cache containing all
nonsurvivors incurs bounded cost. Thus any finite-ratio roster
reaches one survivor, which supplies the common hole for the next
phase. Offline can omit the final survivor throughout a phase,
changing its cache at most once on the first miss. In fact its
old hole is precisely the first request, and it then evicts the
page that will survive.
Arbitrarily many phases remove any additive allowance.

With $b$ equal labels each deletion costs at least
$\lceil b/j\rceil/b$. Together with the first request this
proves the lower bound of Theorem~\ref{th:paging}.

\subsection{The deletion tree}\label{sec:pg-obstruction}
Equality in the harmonic bound forces many different partitions
of the \emph{same} seed. We first make this necessity precise in
a finite game, so that it applies even to competitive infima with
unbounded additive allowances.

Charge one for the first request of a phase. Allow the roster
to distribute its labels arbitrarily among $K$ survivors. After
each deletion charge the mass on the deleted page, allow the
labels there to move freely to any survivors, and freeze all
others. Stop with one page left. This relaxes the phase above,
since only the labels on the deleted page can move during clearing.
For fixed finite weights the best worst-case phase charge lower
bounds the competitive infimum, by repeating a worst branch
from the actual public state at the start of each phase.
For fixed weights a minimizing tree exists, since there are
only finitely many possible assignments and histories.
Thus if a law has competitive infimum $H_K$, its weights
admit a tree with worst branch cost at most $H_K$.

When the worst branch costs $H_K$, every node with $j$ survivors
has exactly $1/j$ mass on each. Indeed a largest-mass deletion and
the guaranteed remaining harmonic cost would otherwise beat the
bound at the root. Equality there passes the same requirement to
every child, and induction applies. In particular, deleting a
page with $j$ survivors splits its labels into $j-1$ groups, each
of mass
\[
 d_j=\frac1{j-1}-\frac1j=\frac{1}{j(j-1)} .
\]
This holds for every possible choice of that page. At a fixed
node, combining these counterfactual splits for all pages gives
a partition of the seed into $j(j-1)$ equal parts.

For a fixed countable seed the same necessity follows by a limit.
Restrict to a finite prefix of mass $s$ and normalize. For each feasible
ratio $\alpha$ and every request sequence $\sigma$,
\[
 s\,\E A_{\rm prefix}(\sigma)\le \E A(\sigma)
 \le \alpha\OPT(\sigma)+C_\alpha .
\]
The phase lower bound for this prefix gives a relaxed value at
most $\alpha/s$, hence at most $H_K/s$ by taking the infimum.
Extend a minimizing tree arbitrarily on omitted labels. Its cost
under the full law is at most $H_K+K(1-s)$. Along a diagonal
subsequence as $s\to1$, each label's choices stabilize at every
deletion history. Branch costs converge by summability, giving
a balanced tree for the full law.

These partitions supply constraints on the probabilities even
if we ignore the history leading to a node. A second constraint
uses the history. On a path ending with $h$ survivors, record
the labels on one final page. For each earlier size $j>h$,
this list contains $j-1$ disjoint groups of mass $d_j$.
Indeed the page could have been deleted then, and all the
labels it held at that moment remain on it at the end. The
groups for different sizes may overlap.

\subsection{From shrinking lists to permanent caches}
Consider the following assignment problem. Each label has a list
of $j$ pages and chooses one as its hole. Lists may be different.
Initially $j=K$. Each step removes one page from each list, reducing
$j$ by one. Only a label whose hole disappeared can change its
choice. Suppose there is a causal rule keeping hole mass at each
page at most $u_j$ for every $j$, where $u_1=1$.
We show that the same seed gives paging ratio $\sum_{j=1}^K u_j$.

We follow the Partition algorithm of McGeoch and Sleator
\cite{McGeochSleator1989}, assigning the marks of all labels
simultaneously. Use an ordered partition $S_0,S_1,\ldots,S_m,T$, initially with
$m=0$, $T$ the initial cache and $S_0$ its complement.
Intermediate sets may be empty. Set
\[
 q_0=0,\qquad q_i=q_{i-1}+|S_i|-1>0\quad(1\le i\le m),
 \qquad q_m+|T|=K.
\]
For each label put $M_0=\varnothing$. At level $i$ its list is
$M_{i-1}\cup S_i$ of size $j_i=q_i+1$. Remove the hole chosen
by the assignment rule to obtain the marked set $M_i$.
The physical cache is $M_m\cup T$. Use a separate instance of the
rule at each level, all with the same labels. No independence
between levels is needed.

A request in $T$ changes nothing. For a request $v$ in $S_0$,
remove $v$ from $S_0$, append the old $T$ as a new intermediate
level and set $T=\{v\}$. The new lists are precisely the old caches,
of size $K$. Each label evicts its chosen hole and loads $v$.

For a request $v\in S_i$, $1\le i\le m$, move $v$ from $S_i$ to
$T$. Every quota from $i$ through $m$ decreases by one. Process
these levels in increasing order. At level $i$ each list loses
$v$. Whenever a list loses a page $x$, either $x$ was marked
and its hole stays fixed, or $x$ was the hole and the new hole is
chosen among the old marks. In either case the new marked set
is the old one minus exactly one page. This is the page lost from
the next list for this label. Thus the last marked set loses one
page and the cache adds $v$. On a hit the lost page propagates as
$v$ all the way up, so no physical move occurs. On a miss this is
exactly one replacement. If any quota has become zero, merge all
sets through the last zero quota into $S_0$ and renumber.
The marked set at that boundary is empty for every label, so
higher lists and caches are unchanged. Keep the entire assignment
state of each surviving level. Even in an infinite universe $S_0$
is specified by its finite complement, and ties can use initial
cache order followed by order of first request.

Use potential $\sum_{i=1}^m\sum_{h=2}^{j_i}u_h$.
A miss on a request from $S_i$ requires $v$ to have been a hole
at some level from $i$ through $m$. Its probability is at most
$\sum_{\ell=i}^m u_{j_\ell}$, paid by the potential decrease.
Dropping levels can only help. A request from $S_0$ costs one
and increases the potential by $\sum_{h=2}^K u_h$.

For completeness, the number of requests from $S_0$ is at most
offline cost. For any comparison cache $C$ use
\[
 \Psi=\max_{0\le i\le m}
 \bigl(|C\cap(S_0\cup\cdots\cup S_i)|-q_i\bigr)\ge0 .
\]
Initially $\Psi=0$. On an intermediate request, each affected
prefix loses the page and one unit of quota. Its excess cannot
increase on a hit and increases by at most one on a miss.
Merging retains only old prefix boundaries. A request in $T$
obeys the same bounds. On an $S_0$ request all old prefixes lose
the page at fixed quotas. On a hit $\Psi$ was at least one and
drops by at least one, and on a miss it cannot rise. The new
last prefix has excess zero. This proves the comparison by summing.

For equal labels assign new or displaced holes one at a time to
a least occupied page in their own list. Before assignment there
are at most $b-1$ other holes, so the new count is at most
$1+\lfloor(b-1)/j\rfloor=\lceil b/j\rceil$. Retained holes respect
the new bound since $j$ decreases. This proves the exact formula.

On $K+1$ pages a finite vector of positive label probabilities
admits an $H_K$-competitive roster if and only if it admits a
balanced deletion tree. The converse constructs new policies
for the given weights. The quotas imply
$|S_0|+m=1$, so there is at most one intermediate level,
whose lists and deletions are common. A balanced tree gives
exactly the required assignments. We next show what it costs
to run the same tree on a larger universe.

\section{Completing a deletion tree on any universe}
\label{sec:transfer}

A deletion tree assigns holes on a single list. In the paging
simulation two labels can have different lists, even at the
start of a level. We will keep the tree on levels that start
from a common terminal set. On the other levels the extra
eligible pages allow us to save enough on the first charge
to pay for all later rounding.

\begin{theorem}\label{th:transfer}
Let $S(K;K+1)$ and $S(K;X)$ denote unrestricted support
on $K+1$ pages and on $X$, respectively. For every $|X|\ge K+1$,
\[
           S(K;K+1)\le S(K;X)\le S(K;K+1)+O(K^2).
\]
There is a law on $X$ satisfying this upper bound, attaining
$H_K$ and using $2\log_2 K+O(1)$ fair bits in expectation.
No fixed worst-case bound on the number of bits suffices
when $K\ge3$.
\end{theorem}

Write $\{w\}=w-\lfloor w\rfloor$. Change the units so that
the total mass is $L$. For each label of a balanced tree we
can replace its mass $w$ in these units by $1+\{w\}$.
This changes the law and may add probability values. The
loads on all pages still agree with $L/j$ modulo one.
The next lemma shows how to supply the missing integer mass.
We give a general version because later we will construct the
residues directly.

\subsection{From residues to exact loads}
Let $B_0\ge1$ be an integer and $L\ge K^{20}B_0$ a real number.
Suppose $m_0$ positive labels of total mass $C\le2K^3 B_0$
follow a legal common deletion tree. If $r_x$ is their load at
page $x$ at a node with $j$ survivors, assume
\begin{equation}\label{eq:residue}
                  L/j-r_x\in\mathbb Z
                  \quad\text{at every page of every node}.
\end{equation}
In particular $L-C$ is integral.

\begin{lemma}\label{lem:complete}
Under \eqref{eq:residue} there is a paging algorithm on $X$
attaining $H_K$ with at most
$m_0+O(K^2(1+\log L/\log K))$ labels. It keeps the specified
masses and uses only positive integer masses for the new labels.
All masses are divided by $L$ for sampling.
\end{lemma}
\begin{proof}
Add $K+1$ labels called anchors of mass $A=K^7B_0$ each. The
remaining mass $M=L-C-(K+1)A$ is a positive integer. We use
the \emph{same} list of integer weights for $M$ at every level,
supplied by the variable-capacity form of
Theorem~\ref{th:radix} in Appendix~\ref{sec:radix}. Its rule
allows individual integer capacities $U_j(x)$ on the union of
the current lists. We will check that
\begin{equation}\label{eq:quota-test}
 U_K(x)\ge 0.9M/K,\quad
 U_j(x)-U_{j+1}(x)\ge\frac{0.9M}{j(j+1)},\quad
 \sum_{x\in J}U_j(x)\ge M\quad (|J|=j).
\end{equation}
These conditions allow each level to use its own capacities.

\paragraph{Choosing anchor holes.}
At a level's creation let $T$ denote the old terminal set,
now becoming an intermediate set. Require every page of $T$
to be the new hole of at least one anchor. This coverage
persists for every page still in that intermediate set, since
the hole of a label is frozen until it leaves its list.
After initialization, an anchor losing its hole chooses any
eligible page. Let $a_x$ be the current anchor mass at $x$
in this level.

If there is no old intermediate level, the lists initially
coincide with $T$. Cover all $K$ pages and repeat one.
The new level stays at the bottom as long as it exists,
so all its deletions are common. Call it a common level.

Otherwise the $K+1$ old anchor caches are not identical.
Indeed no page of $S_0$ lies in a cache and every page of
an old intermediate set is absent from some anchor cache
by coverage at its own level. Their intersection is therefore
contained in $T$, of size less than $K$. These caches are the
new lists. Each has size $K$ and their union has size at least
$K+1$, so Hall's theorem gives distinct representatives.
They can cover $T$, since any missing page of $T$ is eligible
everywhere and can replace a representative outside $T$.
Choose these representatives as holes. Call this a dispersed
level and retain this designation even if earlier levels later
disappear. This proves coverage by induction.

\paragraph{Common levels.}
Follow the specified deletion tree with the original $m_0$
labels. Use capacities
\[
 U_j(x)=L/j-r_x-a_x .
\]
They are integers of sum $M$ over the $j$ pages. Thus the
integer assignment realizes load $L/j$ on each page. The mass
charged to this level for all requests, divided by $L$, is at
most $H_K-1$.

\paragraph{Dispersed levels.}
Here the $m_0$ labels may use any legal choices, retaining
surviving holes. Write $g=3K^4B_0$. Set
\[
 U_K(x)=\left\lfloor (L-C)/K-a_x-g\right\rfloor,\qquad
 U_j(x)=\left\lceil (L-C)/j-a_x\right\rceil\quad(j<K).
\]
Every $K$ pages initially miss at least one anchor, so their
capacities sum to at least $M+A-K(g+1)\ge M$. At smaller
sizes every $j$ pages contain at most the total anchor mass,
giving the required sum.

In both kinds of levels $|U_j(x)-M/j|\le 5K^8 B_0$, by
\eqref{eq:residue} and the bounds on $C,g$ and the anchor
mass. This proves the first two tests of~\eqref{eq:quota-test}
since $M\ge B_0(K^{20}-2K^3-(K+1)K^7)$.
In particular the capacities leave room even for a move of
all the anchors to the same page.

Charge a level when a request affects it in the Partition
update, just before its lists shrink. Its charge in mass
units is the mass of holes at the \emph{requested} page,
which need not be the page removed from each list. The charges
cover every miss on an intermediate request as in
Section~\ref{sec:paging}. A dispersed level's first such
charge is at size $K$. Its lists have not yet shrunk, so
the initial anchor holes are still distinct. The charge is
at most $L/K+C-g$. Every later
charge is at most $L/j+C+1$. Renumbering preserves the level's state and
classification. Each charge reduces its list size by one, and a
discarded level never resumes. Thus there is at most one charge at
each size $j=K,\ldots,2$. Thus, if there is a first charge,
the sum is at most
\[
 L(H_K-1)+K(C+1)-g\le L(H_K-1).
\]
If the level is dropped before a charge the sum is zero.
Dividing by $L$, either kind of level costs at most $H_K-1$.
Each request from $S_0$ creates one level and costs one.
The offline comparison of Section~\ref{sec:paging} finishes
the proof. All labels use their fixed masses throughout and
the choices in every level depend only on the public history.
\end{proof}

\begin{proof}[Proof of Theorem~\ref{th:transfer}]
Restriction gives the lower bound. We will use
$S(K;K+1)\le K^3$ for large $K$. For an independent proof,
take $b=L_K$ in Theorem~\ref{th:radix} of
Appendix~\ref{sec:radix}. The resulting weights attain the
uniform loads $b/j$ on shrinking lists and use
$O(K^3/\log K)$ labels since $\log L_K\sim K$.

Take a minimum balanced tree on $K+1$ pages. We can choose
rational weights, since its balance equations have rational
coefficients and its positive real solution can be approximated
within the solution space by rational ones. Set $L=K^{20}$
and replace its label masses by their residues plus one as
above. Their total mass is at most $2K^3$. The lemma with
$B_0=1$ adds only $O(K^2)$ labels, as claimed. This argument
also shows that taking competitive infima on $K+1$ pages
does not lower the support. The finitely many small values
of $K$ are covered by increasing the absolute constant.

The original labels have total probability at most $2K^{-17}$.
Separating them from the $O(K^2)$ new labels costs at most
one bit in entropy. Within each class the conditional entropy
is bounded by the log of its cardinality. Thus the total
Shannon entropy in bits is at most $2\log_2 K+O(1)$.
Every discrete law attaining $H_K$ has Shannon entropy at least
$\log_2(K(K-1))$ by combining all possible first-deletion splits.

To sample a finite law, partition the unit interval into
intervals of lengths $p_i$. Read a uniform binary expansion
until its dyadic cell lies within one interval. Conditional on
interval $i$, reading more than $q$ bits has probability at
most $\min\{1,2^{1-q}/p_i\}$ since only its endpoints can cause
ambiguity. Summation gives conditional expectation at most
$\log_2(1/p_i)+4$. Conversely each stopping string of length
$\ell$ has probability $2^{-\ell}\le p_i$ for the selected
policy, so Shannon entropy lower bounds expected length.
Finally, a bounded sampler can be padded to a uniform draw
with a power of two outcomes, impossible for $K\ge3$ by
Theorem~\ref{th:paging}.
\end{proof}

\section{A lower bound from the first few deletions}
\label{sec:window}

At the root, combining the splits for all possible first deletions
partitions the law into $K(K-1)$ equal parts.
A single such split cannot force more than $K(K-1)$ labels.
The reason we need more is that a page that survives many
deletions has to realize many different splits of nearly
the same set of labels.

\begin{theorem}\label{th:window}
For $A=\log K$ and $B=\log A$,
\[
                    S(K)\ge (2-o(1))\,K^2 A/B .
\]
More precisely, with Euler's constant $\gamma$ and
$R=\log B+\gamma+1$,
\begin{equation}\label{eq:lowerfine}
 S(K)\ge
 \frac{2K^2 A}{B+2\log B-\log R+2+\log 2-1/(2R)
                        +O((\log B)/B)} .
\end{equation}
\end{theorem}

The proof uses sparse random signs. If a group of $r$ labels
can supply a prescribed mass, we can switch the signed sum
by that mass by specifying only about $r/2$ nonzero signs.
The entropy cost of the signs is small. On the other hand,
many disjoint groups allow many independent switches. We
choose steps whose denominators contain different large
primes, so that the entropy contributions add.

\subsection{The cost of independent switches}

Consider a balanced tree with $M\le K^2 A$ labels, as the
claim is immediate otherwise. Let $w=\lfloor K/B\rfloor$
and $h=K-w$. Choose a path from $K$ to $h$ pages. For each
of the original pages take the list of labels it holds just
before deletion, or at the end if it survives. A label appears
once initially and once more each time it moves. Under uniform
random deletions the expected number moved at size $j$ is $M/j$.
Fix a path with total list length at most
\[
              C_w M,\qquad C_w=1+\sum_{h<j\le K}1/j .
\]
At step $j$, the list of each current page contains $j-1$
disjoint groups of mass $d_j$, one for each possible recipient
if that page were deleted. Across the $j$ pages these groups
use exactly $M$ labels in total.

For each prime $p>K/B^2$ with $p\le K$ and $p\nmid K$ put
$j_p=1+p\lfloor K/p\rfloor$. Keep the indices $j_p>h$,
forming a set $J$. They are distinct, since $p>\sqrt K$
for large $K$. The denominator of $d_{j_p}$ contains $p$,
while the denominator of every $d_i$ with $i>j_p$ does not.

On each list put independent signs $X_i=1,-1,0$ on its
positions with probabilities $\rho/2,\rho/2,1-\rho$, where
$\rho=|J|/(4KB)$. For a list of masses $z_i$ set
$Z=\sum_i z_i X_i$. Let $G_{>j}$ be the subgroup of $\mathbb R$
generated by the $d_i$ with $i\in J$, $i>j$, starting with
$\{0\}$. Define $G_{\ge j}$ similarly. All random variables
here have finite support, even for irrational masses. By the
chain rule in decreasing order of $j$,
\[
 H(Z)\ge\sum_{j\in J}H(Z\bmod G_{>j}\mid Z\bmod G_{\ge j}).
\]
The order of $d_{j_p}$ modulo $G_{>j_p}$ is at least $p$,
possibly infinite. Keep just the terms where the page is
still present.

For one such step, consider a group of $r$ entries. Pair every
pattern with $\lfloor r/2\rfloor$ minus signs and zeros
elsewhere with the pattern having plus signs on the complement
and zeros elsewhere. The two outcomes differ by $d_j$. Accept
the less likely pattern and thin its partner independently
until their probabilities agree. Writing $a=\lceil r/2\rceil$,
the success probability is
$2\binom ra(\rho/2)^a(1-\rho)^{r-a}$, which is at least
\[
       \frac{\rho}{r+1}\big(2\rho(1-\rho)\big)^{r/2},
\]
using $\binom r{\lfloor r/2\rfloor}\ge 2^r/(r+1)$.
Reveal the successful pairs without their orientations, all
failed patterns, and the signs outside the groups. Given this
information, the remaining choices in the $T$ successful
groups are independent fair bits. Thus
\[
        Z=Z_0+d_j U,\qquad U\sim\operatorname{Bin}(T,1/2),
\]
where $Z_0$ is determined by the revelation. So is
$Z\bmod G_{\ge j}$.

If $\mu=\E T$, it follows that
\[
 H(Z\bmod G_{>j}\mid Z\bmod G_{\ge j})
                          \ge \tfrac12\log\mu-O(1).
\]
Indeed, after conditioning on the revelation, $U$ is read
modulo an order greater than $\sqrt K$. Folding a unimodal
law modulo $d$ bounds its largest atom by twice its original
maximum plus $1/d$, by summing over adjacent blocks of length
$d$ on either side of its mode. Since $T\le K$, the reduced
binomial thus has largest atom $O((1+T)^{-1/2})$. The
successes are independent, so a Chernoff bound gives
$\E\log(1+T)\ge\log\mu-O(1)$.

\subsection{Adding the contributions}

Put $D=\log(1/(2\rho(1-\rho)))$ and let $H_\rho$ be the
entropy in nats of one ternary sign, so
\[
 H_\rho=-(1-\rho)\log(1-\rho)-\rho\log(\rho/2).
\]
Average $\log\mu$ over the $j$
pages present at size $j$. The log of the average success
probability on each page is at least the average of its logs.
The mean group length over all pages is $\bar r=M/[j(j-1)]$.
By concavity of $\log(1+r)$,
\[
 \overline{\log\mu}\ \ge\
 \log(j-1)+\log\rho-\log(1+\bar r)-\tfrac12 D\bar r .
\]
Here $\log(1+\bar r)=O(B)$ and $\log(1/\rho)=O(B)$, the latter
already from the primes in $(h,K)$ by the prime number
theorem with its classical error term
\cite[Chapter~6]{MontgomeryVaughan}. Summing over $J$ and
bounding the total entropy of the outputs by the cost
$C_w M H_\rho$ of all signs gives
\begin{equation}\label{eq:windowfinite}
 M\ \ge\
 \frac{2(A-O(B))\sum_{j\in J} j}
 {D\sum_{j\in J}1/(j-1)+4C_w H_\rho}.
\end{equation}
Already $|J|\ge(1-o(1))K/(AB)$ gives the leading bound,
since $D\le B+O(\log B)$ and $K H_\rho/|J|=O(1)$.

\paragraph{Locating the primes in the window.}
To obtain \eqref{eq:lowerfine}, set $y_j=(K-j)/w$ and let
$\bar y$ be the mean of $y_j$ over $J$. We claim
\begin{align*}
 R'=\frac{AB}K |J| &=\log B+\gamma+1+O(1/B),\\
 R'(1-\bar y)&=\tfrac12(\log B+\gamma)+\tfrac34+O(1/B).
\end{align*}
Group primes by $l=\lfloor K/p\rfloor$. In the variable
$y=(K-lp)B/K$ the interval runs from zero to
$v_l=\min\{1,B/(l+1)\}$. With normalization $AB/K$, the
prime number theorem lets us integrate against $dy/l$.
In detail, the change from $y_j$ to $y$ and rounding
endpoints cost $O(B/K)$ per weight and $O(1)$ primes per
interval. Omit the at most one prime dividing $K$. On
$[K/B^2,K]$, replacing $1/\log p$ by $1/A$ has relative
error $O((\log B)/A)$. Partial summation for the monotone
weight $1-y$ costs at most a constant times the uniform
prime number theorem error per interval, negligible even
after summing over $l\le B^2$. The cut at $K/B^2$ and
extension of the resulting sums to infinity cost $O(1/B)$.

Thus we sum $v_l/l$ and $(v_l-v_l^2/2)/l$, respectively.
The terms with $l+1\le B$ give the harmonic sum
$\log B+\gamma+O(1/B)$ and half that sum. In the tail,
\[
 \sum_{l+1>B}\frac B{l(l+1)}=1+O(1/B),\qquad
 \sum_{l+1>B}\frac{B^2}{2l(l+1)^2}=\tfrac14+O(1/B).
\]
This proves both estimates. In particular
$2\bar y=1-1/(2R)+O(1/B)$.

Finally $\rho=R'/(4AB^2)$ and
$H_\rho=\rho(\log(1/\rho)+O(1))$. We have
\[
 \sum_{j\in J}j=K|J|(1-\bar y/B+O(1/K)),\qquad
 \sum_{j\in J}\frac1{j-1}=
          \frac{|J|}{K}(1+\bar y/B+O(B^{-2})).
\]
Since $C_w=1+O(1/B)$, we obtain
\[
 D=B+2\log B-\log R+\log 2+O(1/B),\qquad
 \frac{4KC_wH_\rho}{|J|}=1+O((\log B)/B).
\]
On normalizing \eqref{eq:windowfinite} to numerator $2K^2A$,
its denominator is
\[
 D+2\bar y+\frac{4KC_w}{|J|}H_\rho+O((\log B)/B)
   =B+2\log B-\log R+\log 2+2-\frac1{2R}+O((\log B)/B).
\]
This proves Theorem~\ref{th:window}. In particular the $O(K^2)$
loss in Theorem~\ref{th:transfer} is lower order, so
$S(K;X)\sim S(K;K+1)$ uniformly over page universes.

\section{A static problem equivalent to minimum support}
\label{sec:static}

For every integer $j$ in $(K/2,K]$ we need $j-1$ disjoint
sums of $d_j=1/[j(j-1)]$. Let $D_K$ be the least length
of a list of positive real numbers meeting these requirements.
Positions may be reused for different $j$. The total of the
list is arbitrary. Let $D_K^\pm$ denote the corresponding
minimum with arbitrary real entries and a choice of sign on
each term. We call either list a dictionary.

\begin{theorem}\label{th:static}
Uniformly in the universe,
\[
             S(K)\asymp K D_K\asymp K D_K^\pm .
\]
\end{theorem}

For the lower bound follow a path to $\lfloor K/2\rfloor$
survivors and take the page with the fewest labels. Its final
list is a positive dictionary by Section~\ref{sec:pg-obstruction}.
Thus $S(K)\ge\lfloor K/2\rfloor D_K$. We have $D_K^\pm\le D_K$
and $D_K^\pm\ge K-1$. It remains to implement a signed
dictionary of length $m=D_K^\pm$ with $O(Km)$ labels.

\paragraph{Simultaneous requests.}
We use the identity
\begin{equation}\label{eq:telescoping}
                 d_j=a\sum_{r=a(j-1)+1}^{aj}d_r
\end{equation}
to reach smaller sizes. This can request several positions
at once, some of them repeatedly. Related batch-code constructions use partitions
\cite{Kong2023} and finite-geometric line sums \cite{Polyanskii2019}.
Here we only need to handle a small number of frequently
requested positions.

\begin{lemma}\label{lem:hot}
For any list of $m$ real entries and integer $t\ge2$ there is a
list of $O(m\log(2t))$ reals which can answer the following
simultaneous requests for the original entries by disjoint signed
sums. Each position is requested at most $t$ times and at most
$m/t^{12}$ positions are requested more than $C\log(2t)$ times,
for an absolute constant $C$.
\end{lemma}
\begin{proof}
Keep $\lceil C\log(2t)\rceil$ copies to handle the low counts.
Bounded $t$ can be handled by direct repetition. If $m<t^{12}$
there are no high counts. Otherwise set
$u=\lceil m/t^2\rceil$. Take three independent random permutations
of the positions, each cut into $u$ blocks of size at most $t^2$.
There exists a choice allowing any set of at most $m/t^{12}$
positions to be matched to distinct containing blocks, treating
blocks in different permutations as distinct. Indeed, for a
Hall violation on $a$ positions, the union bound is at most
\[
 \binom ma\binom{3u}a (at^2/m)^{3a}
 \le (C' at^4/m)^a .
\]
The probability bound follows by sampling without replacement
in each permutation. When $a\ge1$ is possible, $m\ge t^{12}$,
so $u\le2m/t^2$. Summing for $1\le a\le m/t^{12}$ gives less
than one for large $t$.

Within each block place the entries at distinct points in an
affine plane over a field of size the least power of two at
least $t$, padding by zeros. Store the values and all line
sums. These cost $O(t^2)$ per block and $O(m)$ in total. A matched position can
be read $t$ times, using distinct lines through it. For each
line subtract the values of its other points from the stored
sum. These sets are disjoint because the common point is
never read. Each block serves just one matched position.
\end{proof}

\paragraph{A list for each scale.}
For every power of two $t\le K/2$ we construct a list of
$O(m\log(2t))$ positions that supplies $j-1$ disjoint
signed sums of $d_j$ whenever $K/(2t)<j\le K/t$ and $j\ge2$.
First extend the original dictionary to $K/4<j\le K$.
For $K/4<j\le K/2$ take $a=\lfloor K/j\rfloor\in\{2,3\}$
in \eqref{eq:telescoping}. For large $K$ the smallest
index on the right is greater than $K/2$, since $j>K/(a+1)$.
Use separate copies multiplied by $a$ for each pair of $a$
and offset from $aj$. Only a constant number are needed.
Each summand has at least $j-1$ recoveries.

For $t\ge2$ use \eqref{eq:telescoping} with $a=t$.
All indices $r$ on the right exceed $K/4$, as $j-1\ge j/2$,
and $r-1\ge t(j-1)$. For each $r$ independently choose $j-1$
of its disjoint representations uniformly without replacement.
Each entry of the extended dictionary is requested at most
once for each $r$, with probability at most $1/t$.
Its total count is dominated by a binomial variable with
parameters $(t,1/t)$. The probability of exceeding $C\log(2t)$
is at most $t^{-12}$ for $C$ large enough, by the bound
$\Pr[X\ge u]\le(e/u)^u$. For an extended dictionary of length $M=O(m)$,
the expected number of positions above the threshold is at most
$M/t^{12}$. Hence some choice satisfies
Lemma~\ref{lem:hot}. That lemma provides a \emph{fixed} list
working for every such choice, so we may make a different
choice for each $j$. Multiply its entries by $t$ and combine
one representation from each $r$ for each of the $j-1$ outputs.

\paragraph{An implementation through all deletions.}
Put $L=K^{20}B_0$ with $B_0$ a fixed positive integer to be
chosen below. In each scale list, replace each real entry
$w$ by two labels of respective masses
$1+\{Lw\}$ and $1+\{-Lw\}$. Each pair has integer total.
Use separate labels at different scales.
At the root place $\lfloor K/t\rfloor$ copies of this list
on as many distinct pages. Before reaching $\lfloor K/t\rfloor$
survivors, if a holding page disappears move its whole copy
to a survivor without a copy for that scale. There is always
room, and this contributes zero modulo one. Thus at the
start of the scale each survivor has its own copy.

Add one label of mass in $[1,2)$ per initial page so that
each load agrees with $L/K$ modulo one. On a deletion at
size $j$, send each survivor one of the $j-1$ disjoint sums
from the deleted page's own copy for the current scale, using
the indicated signs. This raises each load by $Ld_j$ modulo
one. After moving whole copies for future scales, all remaining
labels of the deleted page have integer total mass, since
$(j-1)Ld_j=L/j$. Send them to any one survivor. No transfer
touches the copy reserved for a surviving page. The invariant
\eqref{eq:residue} follows by induction, using
\[
             O\left(K+\sum_t(K/t)m\log(2t)\right)=O(Km)
\]
labels. If $m\ge K^2$ the claim follows already from
Theorem~\ref{th:radix} at $b=L_K$. Otherwise the total mass is $O(K^3)$ with an absolute
constant independent of $B_0$, so we may take $B_0$ large
enough that the mass is at most $2K^3B_0$. Lemma~\ref{lem:complete} adds $O(K^2)$ labels, proving
Theorem~\ref{th:static}.

\subsection{A short construction for unrestricted support}
\label{sec:short}

Here is a direct way to obtain the upper bound in
Theorem~\ref{th:main-support}. The construction also works
for arbitrary inputs in place of the paging increments.

\begin{lemma}\label{lem:sphere}
Let $m=\log k$ and let $Q$ be an integer with
$\log Q=m^{1/2+o(1)}$. There are $k$ points $a_i$ in
$(\mathbb Z/Q\mathbb Z)^n$, where $n=m^{1/2+o(1)}$ and
\[
           0\le\log(Q^n/k)=O(n\log n+\log Q).
\]
For each $i$ we can choose $t=O(\log m)$ vectors so that,
for every $j\ne i$, at least one of them has nonzero inner
product with $a_j-a_i$ modulo $Q$.
\end{lemma}
\begin{proof}
Take the least $n$ for which, with $R_0=\lfloor Q/(16n)\rfloor$,
\[
                        (2R_0)^n/(1+nR_0^2)\ge k.
\]
Then $n=m^{1/2+o(1)}$ and
$0\le\log(Q^n/k)=O(n\log n+\log Q)\le m^{1/2+o(1)}$.
Indeed the condition holds by $n=\lceil 2m/\log Q\rceil$,
and its failure at $n-1$ gives the upper estimate.
Take $k$ points of equal squared norm in
$[-R_0,R_0)^n\cap\mathbb Z^n$. We now separate one
point from the others by rounding its coordinates repeatedly.

Fix $a$, put $e_0=a$, and set
\[
 s_i=4nR_i^2/Q,\qquad w_i=\operatorname{round}(e_i/s_i),
 \qquad e_{i+1}=e_i-s_iw_i,\qquad R_{i+1}=s_i/2 ,
\]
with coordinatewise rounding. Require
$\langle w_i,\Delta\rangle=0\bmod Q$ for $\Delta=a'-a$.
Before step $i$, a surviving difference satisfies
$\langle e_i,\Delta\rangle=-\|\Delta\|^2/2$ by the sphere
identity and the earlier tests. Hence $\|\Delta\|\le2\sqrt n R_i$,
since $\|e_i\|_\infty\le R_i$. Thus
\[
 |\langle w_i,\Delta\rangle|
 \le(\sqrt n R_i/s_i+\sqrt n/2)\,2\sqrt n R_i
 = Q/2+nR_i<Q.
\]
The test gives exact orthogonality, proving the induction.
The ratio $2nR_i/Q$ starts at most $1/8$ and squares at
every step. For some $t=O(\log m)$ this gives
$2\sqrt n R_t<1$, and then $\Delta=0$.
\end{proof}

\begin{theorem}[Disjoint recovery over abelian groups]\label{th:short}
For $m=\log k$ there is an integer matrix with $k$ columns and
$k\exp(O(\sqrt m\log m))$ rows such that each unit vector
is a sum of rows in $k$ pairwise disjoint ways. Each sum
uses $\exp(O(\sqrt m\log m))$ rows.
\end{theorem}
\begin{proof}
Choose a prime $Q$ with $\log Q\sim\sqrt m$ and use
Lemma~\ref{lem:sphere}. Set $A_j=(a_j,1)$. For target $i$,
lift each of its test vectors $w$ to
$(w,-\langle a_i,w\rangle)$ and let $H_i$ be their span in
$\mathbb F_Q^{n+1}$. The functional $\langle A_i,\cdot\rangle$
vanishes on $H_i$, while each $\langle A_j,\cdot\rangle$ with
$j\ne i$ maps $H_i$ onto $\mathbb F_Q$. It is here that we
use primality of $Q$.

For formal inputs $v_1,\ldots,v_k$ store one entry per point
$x\in\mathbb F_Q^{n+1}$,
\[
          W_x=\sum_j(1-Q\ind_{\langle A_j,x\rangle=0})v_j .
\]
The hyperplane $\langle A_i,x\rangle=1$ splits into $Q^n/h_i$
cosets of $H_i$, where $h_i=|H_i|\le Q^t$. On each coset
the entries sum to $h_iv_i$. Indeed every other functional
vanishes at exactly $h_i/Q$ points there. With $Q^t$ copies
of the table we have at least $Q^n\ge k$ disjoint sums.

Build a second table for a different prime of the same
asymptotic size. For each $i$ the two subgroup orders $h_i,h'_i$
are coprime, so take integers $b_i,b'_i$ with
$b_i h_i+b'_i h'_i=1$. Use inputs $b_i v_i$ and $b'_i v_i$ in
the respective tables. Pair any $k$ of the disjoint sums
in one table with $k$ in the other. Each pair sums to $v_i$.
All signs are absorbed in the stored entries. Each table has
$Q^{n+1+t}=k\exp(O(\sqrt m\log m))$ rows and each recovery
in it uses at most $Q^t=\exp(O(\sqrt m\log m))$ rows.
\end{proof}

The identities use integer coefficients and hence work in
any abelian group. Apply the theorem to $d_2,\ldots,d_K,0$.
We get a signed dictionary of length
$K\exp(O(\sqrt{\log K}\log\log K))$. Theorem~\ref{th:static}
now gives the upper bound in \eqref{eq:main-gap}, completing
the proof of Theorem~\ref{th:main-support}. The refined
construction in Appendix~\ref{sec:projective} saves space
by avoiding the extra coordinate and most of the replication.

\section{How many distinct probabilities are necessary?}
\label{sec:palette}

Let $S_r(K)$ be the minimum support at the harmonic optimum
if the law on distinct policies uses at most $r$ different
positive probabilities. The uniform case $r=1$ requires
$\operatorname{lcm}(1,\ldots,K)$ policies. At the other
extreme, $K^{2+o(1)}$ suffice. The transition between the
two depends on the number $\pi(K)$ of primes up to $K$.

\begin{theorem}\label{th:palette}
Write $A=\log K$, $k=\pi(K)$, and $g=r/k$. Uniformly for
integers $1\le r\le k A^{1/10}$,
\begin{equation}\label{eq:frontier}
 \log\frac{S_r(K)}{K^2}
  =(1+o(1))\,\frac{K}{r}
       \left(1-\frac{\min(g,1)}{2}\right).
\end{equation}
In particular, for any positive integer budget $r=r(K)$,
one can attain $H_K$ with $K^{2+o(1)}$ policies if and only if
$r/\pi(K)\to\infty$. Both conclusions hold on every universe
of at least $K+1$ pages, even if we take competitive infima.
\end{theorem}

For $r\sim g_0\pi(K)$ with $0<g_0<\infty$, the overhead
above $K^2$ is $K^{f(g_0)+o(1)}$, where
\[
 f(x)=\begin{cases}
  1/x-1/2&0<x\le1,\\
  1/(2x)&x\ge1 .
 \end{cases}
\]
Thus half as many probabilities as primes give support
$K^{7/2+o(1)}$, one per prime gives $K^{5/2+o(1)}$, and
twice as many give $K^{9/4+o(1)}$. The change of slope at
one comes from a rank constraint. Each independent row can
save half a logarithm in a determinant bound, but the number
of such rows cannot exceed either budget.

\subsection{One determinant for all the large primes}\label{sec:lower-primes}

Write $M=K^2 U$ for the support of a law with competitive
infimum $H_K$ and at most $r$ probability values. By Section~\ref{sec:pg-obstruction} these
weights admit a balanced deletion tree on $K+1$ pages.

Follow a path to $\lfloor K/2\rfloor$ pages and choose a
surviving page with at most $3KU$ labels. Write $N_i$ for
the number with the $i$th probability on its final list.
At each earlier step with $j$ pages, the chosen page could
have been deleted and would then have sent out $j-1$ disjoint
groups of mass $d_j=1/[j(j-1)]$. All these labels are still
on the page. At least $K/5$ of the groups contain at most
$16U$ labels each. Represent each such group by its row of
multiplicities in $\mathbb Z^r$. Within a step, the sum of
the rows is coordinatewise at most $(N_i)_i$.

For every prime $\sqrt K<p\le K$ not dividing $K$, take
\[
                 j_p=1+p\lfloor(K-1)/p\rfloor .
\]
These $d=(1+o(1))K/A$ indices are distinct and exceed
$\lfloor K/2\rfloor$. The denominator of $d_{j_p}$ contains
$p$, while no $d_j$ with $j>j_p$ has this property.

Begin with a basis over $\mathbb Q$ of the span of all within-step differences
of the short rows at these indices, chosen from the differences
themselves. In decreasing order of $j_p$, take one representative
row at each step, adjoining it to the basis if it is independent.
Suppose $u$ representatives enter the basis. Pick any nonzero
maximal minor $\Delta$ of the resulting row matrix.

Every prime whose row was skipped divides $\Delta$. Indeed,
let $a$ be the least positive integer for which $a$ times
the skipped row is an integer combination of the rows
already chosen. Evaluating on the actual probability vector
annihilates all differences and forces $p\mid a$ by the
denominator property. Some coefficient on the other side
is nonzero modulo $p$, by minimality. Thus the earlier rows
are dependent modulo $p$, even when later rows are added.
Consequently
\begin{equation}\label{eq:det-low}
             \log|\Delta|\ge (d-u) A-o(K).
\end{equation}
Here $\sum_{p\le K}\log(K/p)=o(K)$ by the prime number theorem.

For the opposite bound, divide column $i$ by $\sqrt{1+N_i/U}$.
Restoring the scales costs at most
\[
 \frac r2\log(1+3K/r)=o(K)
\]
in the logarithm of the determinant, since $r=o(K)$.
Each difference row has norm at most $32U$. Replace every
chosen representative by the mean over its short rows. This
does not change the determinant because all within-step
differences lie in the initial span. After scaling, the
squared norm of the mean is at most
\[
 \frac{25}{K^2}\sum_i\frac{N_i^2}{1+N_i/U}
                       \le \frac{75U^2}{K}.
\]
Hadamard's inequality now gives
\[
 \log|\Delta|\le r\log U-\tfrac12 u A+o(K),
 \qquad
 r\log U\ge (d-u/2)A-o(K).
\]
We used $U\ge1$ for large $K$, by Theorem~\ref{th:window}.
Since $u\le\min(d,r)$, this proves the lower bound
in \eqref{eq:frontier}.

\subsection{A recovery table with small integer coefficients}

The factor $1/2$ in the construction has a different origin.
We will encode many primes at once. A single occurrence of
an input in the recovery equations may have a coefficient
as large as the square root of the number of primes, up to
a subpolynomial factor. We must pay for this coefficient by
repeating probability values.

\begin{theorem}\label{lem:reuse}
Put $m=\log k$. In addition to $k$ formal inputs, one can
store at most $k\exp(-m^{0.5004})$ rational linear forms in
them with the following properties. For a common positive
integer $D$ with $\log D=o(m^{0.9})$, each $Dv_i$ is given
by $k$ integer linear combinations of the stored entries
including the inputs. For a fixed $i$ each combination reads
at most $\exp(o(m^{0.9}))$ entries, and each entry occurs
in at most $\exp(o(m^{0.9}))$ combinations. Coefficients of
the original inputs have magnitude at most
\[
                      \exp(m/2+o(m^{0.9})).
\]
All other coefficients have $m^{O(1)}$ bits.
\end{theorem}

Appendix~\ref{sec:sparse-fourier} proves the theorem.
The construction uses a decomposition of the Fourier matrix
into low-rank and sparse parts. Both the rows and the columns
of the sparse part must have few nonzeros. The low-rank part
must admit a factorization whose left factor has the same
property. In addition, after clearing denominators, we need
a bound on the sizes of the integers. We obtain all these
properties by cutting a product of triangular matrices at
the first atypical intermediate index.

Over the rationals this gives a systematic linear code of
length $k+o(k)$ with $k^{1-o(1)}$ disjoint recoveries per
input, each reading $k^{o(1)}$ symbols. Indeed, one recovery
intersects only $k^{o(1)}$ others for the same input, so
greedy selection suffices. This does not guarantee correction
of a fixed fraction of errors.

\begin{proposition}\label{prop:height}
Suppose $k$ real inputs and $a>0$ extra real linear forms
give $t$ linear representations of each $Dv_i$. For each $i$,
each representation uses at most $s$ original inputs, each
input occurs in at most $\mu<t$ representations, and its
coefficient has magnitude at most $H$. Then
\[
 H^2s\mu\ \ge\ D^2(t-\mu)(k/a-1).
\]
In particular the exponent $1/2$ in Theorem~\ref{lem:reuse}
is optimal in this systematic linear model, even over the
reals. The paging lower bound in Section~\ref{sec:lower-primes}
applies independently to every probability law.
\end{proposition}
\begin{proof}
For each $i$, sum $T=t-\mu$ representations that do not
read $v_i$. Write $TD I=X+Y$ for the resulting identities,
where $X$ gives the coefficients on the inputs and $Y$
is the contribution of the extra forms. The diagonal of $X$
is zero, and $\|X\|_F^2\le kTs\mu H^2$ by Cauchy--Schwarz
on each entry. Since $\operatorname{rank}Y\le a$,
\[
 k^2T^2D^2=|\operatorname{tr}Y|^2
 \le a\|Y\|_F^2=a(kT^2D^2+\|X\|_F^2).
\]
Rearranging proves the claim.
\end{proof}

\subsection{Packing several primes into fewer values}

Here is the arithmetic step behind the change of slope.
For $d\ge s$, ordinary place values suffice if we allow
the digits of different inputs to share positions. For $d<s$
we must also use the moduli of the inputs. The next lemma is
about the additive group $\mathbb Q/\mathbb Z$.

\begin{lemma}\label{lem:packing}
Fix positive integers $d,s$, constants $H>1$ and $\xi>0$,
and a function $\eta(K)\to0$. For all sufficiently large $K$,
for all but an $o(1)$ fraction of the ordered tuples of $s$
different primes in $(K/H,K]$, the following holds.
Let $v_i$ be any fractions with the respective prime
denominators. One can choose $d$ values such that every sum
\[
                 \sum_{i=1}^s c_i v_i,\qquad
       c_i\in\mathbb Z,\quad |c_i|\le K^{1/2+\eta(K)}
\]
is an integer combination of these values modulo one with
all coefficients at most $K^{f(d/s)+\xi}$ in absolute value.
The same $d$ values work simultaneously for all such sums.
\end{lemma}

\begin{proof}
First suppose $d\ge s$. Set
$B=\lceil K^{s/(2d)+\xi/2}\rceil$. For $d=s$ just use
the original inputs. Otherwise let $h_i$ be the largest
power at most $B^{(d-s)/s}$ of the $i$th prime in
$2,3,5,7,\ldots$, for
$1\le i\le s$. In the integer coefficient space use the
$s$ vectors $h_i e_i$ and the $d-s$ vectors
\[
                   (B^j\bmod h_i)_{i=1}^s,\qquad 0\le j<d-s ,
\]
with least nonnegative residues. Take the corresponding
linear combinations of the $v_i$ as our $d$ values.
Choose the integer in $[0,\prod_i h_i)$ congruent to
$c_i$ modulo $h_i$ for every $i$. It has at most $d-s$
base-$B$ digits. Using those digits on the last vectors
leaves multiples of $h_i$ in each coordinate. After division
by $h_i$ these are $O_{d,s}(B)$, since
$h_i\asymp_{d,s}B^{(d-s)/s}$. This case works for every tuple.

Suppose next that $t=s-d>0$. Call the primes
$p_1,\ldots,p_d,q_1,\ldots,q_t$ and put
$P=\operatorname{diag}(p_i)$, $Q'=\operatorname{diag}(q_j)$.
Fix a $d$ by $t$ integer matrix $C$ with all square minors
nonzero, for example a Cauchy matrix with denominators cleared.
Consider the lattice of row vectors
\[
 \Lambda=\{x\in\mathbb Z^d:xPC(Q')^{-1}\in\mathbb Z^t\}.
\]
Its index in $\mathbb Z^d$ is $b=\prod_j q_j$. Indeed, the
$j$th congruence is onto modulo $q_j$ and the conditions
can be prescribed independently by the Chinese remainder
theorem.

\paragraph{Why most blocks have short independent vectors.}
Choose the tuple uniformly without replacement. For any
fixed small $\delta>0$, with probability $1-o(1)$ there
is no nonzero $x\in\Lambda$ with
$\|x\|_\infty\le K^{t/d-\delta}$. To see this, fix such an
integer vector and prescribe which $a$ coordinates of $xPC$
vanish over the integers. Necessarily
$a<|\operatorname{supp}x|$, since the corresponding minors
are nonzero. The zero equations determine $a$ of the
$p_i$ once the others are fixed. Each of the other $t-a$
coordinates is a nonzero integer of magnitude
$O_{d,s,C}(K^{1+t/d})$. It has only $O_{d,s,H,C}(1)$ prime
divisors in $(K/H,K]$, one of which must be the corresponding
$q_j$. The probability of the prescribed event, including
the congruences, is at most $K^{-t+o(1)}$. A union bound over
the zero patterns and the $O(K^{t-d\delta})$ vectors proves
the assertion.

By Minkowski's second theorem, the product of the successive
minima of $\Lambda$ in the unit cube is $O_d(b)$. Choose
independent vectors realizing these minima as rows of $U$.
Their norms are at most $O_d(K^{t/d+(d-1)\delta})$, and by
the determinant bound their span over the integers has
index $I=O_d(1)$ in $\Lambda$. This sublattice contains
$I\Lambda$, and $I$ is invertible modulo each prime in the
tuple. In particular, modulo any one
of our primes they generate the same image as $\Lambda$,
also after applying the integer-valued map
$x\mapsto(x,xPC(Q')^{-1})$.

\paragraph{Reading out the prime components.}
Form the integer matrix
\[
                      X=[\,U\mid UPC(Q')^{-1}\,].
\]
For each prime in the tuple its corresponding unit row
belongs to the row space of $X$ modulo that prime. In fact,
take $x=b e_i\in\Lambda$. Modulo $p_i$ the first part
is supported on $i$ and the second vanishes. Modulo $q_j$
the first part vanishes and the second is supported only
on $j$, where the entry $(b/q_j)p_i C_{ij}$ is nonzero.
Normalize in each case.

Write the tuple as $(l_1,\ldots,l_s)$ and choose $z_i$ with
$z_i X=e_i\bmod l_i$. Then the $d$ entries of the row
$Y=\sum_i v_i z_i$ satisfy $YX=(v_1,\ldots,v_s)\bmod 1$.
The coefficients $Xc$ have magnitude at most
$K^{1/2+t/d+(d-1)\delta+o(1)}$, since $p_i/q_j\le H$.
Taking $\delta$ small enough proves the lemma.
\end{proof}

For ordinary sums it costs just one more value per block
to remove all signs. Given $y_1,\ldots,y_d$, store also
$y_0=-\sum_i y_i$. If a combination has coefficients $c_i$
of either sign, use $c_i+b$ copies of $y_i$ and $b$ copies
of $y_0$, where $b=\max(0,-\min_i c_i)$. The largest required
multiplicity at most doubles.

\subsection{From recovery sums to a law on distinct policies}

We first specify how to use a list of residues. We work in
units of total mass $L=K^{20}B_0$, where $B_0$ is a fixed
nonnegative integer power of $K$. In particular $L/K$ is an
integer. Suppose we have a list of length $n_0$ in
$\mathbb Q/\mathbb Z$ from which each $Ld_j$, $2\le j\le K$,
can be obtained by $K$ disjoint ordinary sums modulo one.
Use mass $1+\{x\}$ for entry $x$ and place an identical list
at each page. Add one identical mass in $[1,2)$ per page
to give load $L/K$ modulo one. At a deletion with $j$ pages,
use only the deleted page's original list to send one sum
for $Ld_j$ to each survivor. All labels left on the deleted
page, including those received earlier, have integer total
mass since $L/j-(j-1)Ld_j=0$. Send these to any one survivor.
Thus we maintain the targets $L/j$ modulo one.

Choose $B_0$ to be a power of $K$ large enough that
$K(n_0+1)\le K^3 B_0$. The length estimates below hold
independently of this exponent. The total mass $C$ so far
is at most $2K^3 B_0$. For the two regimes that use this
construction $n_0$ is polynomial in $K$, so $B_0$ and
$L=K^{20}B_0$ can be taken polynomial as well.
Lemma~\ref{lem:complete} adds $O(K^2)$ integer labels.
To limit the number of values, split each such label
according to its binary expansion, keeping its pieces
synchronized. This uses $O(K^2\log L)$ additional labels
and only $O(\log L)$ additional masses. Divide by $L$
to obtain the probabilities.

Throughout the constructions we use the distinguishing prefix
from Section~\ref{sec:attainment} after all splitting, so that
the resulting label weights are probabilities of distinct
policies.

\subsection{Fitting the probability budget}
\begin{proof}[Proof of the upper bound in Theorem~\ref{th:palette}]
It suffices to consider sequences along which $g$ tends
to zero, a positive finite limit, or infinity. Every sequence
has a subsequence of one of these kinds.

\paragraph{Few values, $g\to0$.}
We need a construction that incurs no extra probability
values at all. Distribute the maximal prime powers in
$\operatorname{lcm}(1,\ldots,K)$ among $r$ bins, always
adding the next factor to a bin of smallest product. The
resulting products $b_i$ are coprime in pairs and satisfy
\[
              \max_i\log b_i\le
              r^{-1}\log\operatorname{lcm}(1,\ldots,K)+A .
\]
Take $B_0=1$. At each page use $K b_i$ labels of mass $1/b_i$
for every $i$. The initial load is integral, and the Chinese
remainder theorem supplies $K$ disjoint ordinary sums for
each $Ld_j$ modulo one. The total mass is $K^2r\le K^3$.
Apply Lemma~\ref{lem:complete} directly to these labels.
Only their total mass enters its hypotheses, and the integral
initial load needs no correction. Split every added integer
mass into labels of mass $1/b_1$ which follow the same
rule after the distinguishing prefix. This uses at most
$r$ values, and at most $L\max_i b_i$ labels. Since
$A=o(K/r)$ this suffices.

\paragraph{Preparing the two lists when $g$ stays away from zero.}
Let $H$ tend to infinity slowly enough that
$H\le 2\lceil A^{1/4}\rceil$, and set $J=\operatorname{lcm}(1,\ldots,H)$.
For the fixed-block argument below we will instead hold $H$
at a sufficiently large constant. Let $q_p$ denote the largest
power of $p$ at most $K$. We use
\[
 Ld_j=\frac{L}{j-1}-\frac{L}{j}
    =\sum_{p\mid j(j-1)} a_{jp}/q_p\pmod1,
 \qquad 0\le a_{jp}<q_p .
\]
This is possible since $j$ and $j-1$ are coprime. Prepare
separate tables from Theorem~\ref{lem:reuse} for $p>K/H$
and for $p\le K/H$, always with $p\le K$. Each input count
$k'$ has $\log k'\sim A$. Use $D$ for the multiplier of
the table in question. All rational linear forms are evaluated
on the indicated rational representatives before their values
are reduced modulo one.

For a large prime $p>K/H$ we have $q_p=p$. Set
\[
              v_p=e_p/p,\qquad e_p DJ=L\bmod p .
\]
Such a choice exists since $\log(DJ)=o(A)$. If $j=ph$ or
$j-1=ph$, then $h\le H$ and the required component is
respectively $-(J/h)Dv_p$ or $(J/h)Dv_p$ modulo one. Thus
even after multiplying an entire recovery by the appropriate
integer, every coefficient on an original input has magnitude
at most
\[
                \exp(A/2+o(A^{0.9})).
\]
In particular we have absorbed the scale $L$ into the inputs.

For a smaller prime $p\nmid D$ take $v_p=e_p/q_p$ with
$e_pD=1\bmod q_p$ and multiply the recovery by $a_{jp}$.
Reduce the contribution from each original input $v_l$
in the combination to $u/q_l$ with $0\le u<q_l\le K$.
The separate table is needed because this arbitrary multiplier
could spoil the coefficient bound for large primes. For
$p\mid D$ set $v_p=0$ and supply the required multiples
directly by binary digits of $1/q_p$. There are $A^{O(1)}$
such primes.

\paragraph{Paying for repeated uses.}
For a requested prime, repeat its $k'$ recoveries at most
$\lceil K/k'\rceil$ times to obtain $K$ combinations. Each
stored entry is then used at most $\exp(o(A^{0.9}))$ times.
For each auxiliary form of value $Y$, keep this many copies
of $\pm 2^iY$ for $A^{O(1)}$ binary positions. This suffices
for all multiplied coefficients. By Theorem~\ref{lem:reuse}
the resulting auxiliary values contribute $o(k)$ distinct
entries. For the exceptional primes store $K$ copies per
binary position, still using only $A^{O(1)}$ distinct entries.

For original inputs we specify the values and the number
of copies per use below. Take a fresh set of copies for
each occurrence. If $s$ inputs are treated as a block,
it occurs at most $s\exp(o(A^{0.9}))$ times. Finally take
$\lceil2\log_2 K\rceil$ copies of the whole list, one per
possible simultaneous prime in $j(j-1)$. Match the $K$
recoveries for each prime in any order. The resulting $K$
sums are disjoint and return $Ld_j$ modulo one. Different
$j$ can reuse the same positions. None of the repetitions
increases the number of distinct values.

For clarity, put $F=\exp(o(A^{0.9}))$, allowing this factor
to absorb products of the preceding repetition counts and
powers of $A$. The auxiliary forms cost at most $kF$ labels
per page. Only the binary digit positions and the signs
multiply their number of \emph{different} values, which is
bounded in each table by
$A^{O(1)} k'\exp(-(\log k')^{0.5004})=o(k')$.
The exceptional primes dividing $D$ cost at most $KF$ labels
per page and $A^{O(1)}$ values. It remains to pay for the
original inputs. The next two cases give those costs separately.

\paragraph{A fixed ratio, $g\to g_0\in(0,\infty)$.}
Fix $\xi>0$. Choose fixed integers $d,s$ with
$(d+1)/s<g_0$ and $f(d/s)<f(g_0)+\xi$. Put the large primes
into ordered blocks of size $s$. A random permutation and
Lemma~\ref{lem:packing} give a partition with $o(k)$ primes
in exceptional or incomplete blocks. Each other block
requires $d+1$ values and $O(K^{f(g_0)+2\xi})$ copies per
use, including the removal of signs.

For each exceptional large prime use the two signs of
ordinary base-$B$ digits with
$B=\lceil K^{f(g_0)}\rceil$. For each smaller prime use
base-$B$ digits of $u/q_l$ as above, that is, the entries
$B^i/q_l$ with multiplicities given by the digits of $u$.
Both cost $O_{g_0}(1)$ values per prime and $O(B)$ copies
per use. After fixing $d,s,\xi$ choose a constant $H$ large enough
that these expenses fit the budget, then let $K$ grow. Indeed there are $(1/H+o(1))k$
small primes and the good blocks use at most $(d+1)k/s$
values. All remaining costs, including completion, are
$o(k)$. This gives support at most
$K^{2+f(g_0)+2\xi+o(1)}$. Letting $\xi$ decrease to zero
proves the bound.

\paragraph{A growing ratio, $g\to\infty$.}
Take $H=\lceil g^2\rceil$ and $b=\lfloor g\rfloor-5$.
Use $b$ ordinary digits per large prime with
\[
                         B=\left\lceil K^{1/(2(b-1))}\right\rceil .
\]
For large $K$ we have $B^b>\exp(A/2+o(A^{0.9}))$ for the
specific coefficient bound above, since $A/b\ge A^{0.9}$.
Use the extra value for removing signs on the $b$ place
values of each input. Small primes need at most $2b$ digits
each. They number $O(k/H)$, so all original inputs together
use at most $(b+1)k+O(bk/H)$ values. Even with the other
costs this is less than $r=gk$. The list length is at most
$K B\exp(o(A^{0.9}))$. As $A/g\ge A^{0.9}$, completion
gives
\[
                \log(S_r(K)/K^2)\le (1+o(1))A/(2g).
\]
This proves \eqref{eq:frontier}. The threshold for budgets
above the stated range follows by monotonicity, using at most
$\lfloor k A^{1/10}\rfloor$ different values.
\end{proof}

\subsection{Sharper support bounds for small probability budgets}

For two probabilities Theorem~\ref{th:palette} determines
$\log S_2(K)$ up to $o(K)$. A factor of $K$, or even
$\exp(\sqrt K)$, is invisible at that precision. Here is
a bound on the support itself.

\begin{theorem}\label{th:fixed}
Let $N=L_K=\operatorname{lcm}(1,\ldots,K)$,
$R=(N/K)^{1/r}$ and $A=\log K$. With absolute constants,
uniformly for $1\le r\le K/A^{11}$,
\begin{equation}\label{eq:fixed}
 K\sqrt r\,\min(r,A) R\ \lesssim\ S_r(K)
       \ \lesssim\ r\min(r,A) K R .
\end{equation}
The lower bound holds up to $r=K$.
In particular, on every universe of at least $K+1$ pages
and for each fixed $r$,
\[
             S_r(K)=\Theta_r(K^{1-1/r}L_K^{1/r}).
\]
\end{theorem}

The common factor $\min(r,A)$ comes from comparing different
sizes of the surviving set. A transfer at size $j$ has the
same mass as $\ell$ copies of a sum of transfers at sizes up
to $\ell j$. In the range $K/(3T)\le j\le K/t$ of the
lower bound, where $t\le T=\min(r,\lfloor A/10\rfloor)$,
this works for every $\ell\le t$.
After taking a quotient by short relations, the transfer
vector is therefore divisible by $L_t$. We count how many
independent directions enjoy each such divisibility.
In the other direction, the same least common multiples
allow us to correct the fractional parts of page loads
with very few probability values. Appendix~\ref{sec:fixed}
gives both arguments. When $r$ grows in the common range,
the two bounds in \eqref{eq:fixed} differ by a factor of
order $\sqrt r$.

\subsection{Two probabilities have no limiting constant}

Could we replace the constant factors for fixed $r$ by an
asymptotic equivalent with a constant multiplier? Already for
$r=2$, the multiplier would have to vary with $K$.

\begin{theorem}\label{th:oscillation}
Let $c_K=S_2(K)/\sqrt{K L_K}$. On every universe of at least
$K+1$ pages,
\[
       \liminf_{K\to\infty} c_K=2\sqrt2,\qquad
       2\sqrt{7/3}\le\limsup_{K\to\infty} c_K
                         \le 2\sqrt{8/3}.
\]
In particular $c_K$ does not converge. If the number of primes
$p\le x$ for which $2p+1$ is prime is asymptotic to
$C x/(\log x)^2$ for some $C>0$, then
$\limsup c_K=2\sqrt{7/3}$.

Moreover, if $\limsup c_K<2\sqrt{8/3}$, there exist constants
$x\in(1/3,5/12)$ and $c>0$ such that for infinitely many $K$,
at least $c\sqrt K\log\log\log K/\log K$ primes $p\in(K/3,xK]$
have $2p-1$ or $2p+1$ prime.
\end{theorem}

The hypothesis on primes $p,2p+1$ is
the Sophie Germain case of the Bateman--Horn conjecture
\cite{BatemanHornSurvey}.
This assumption is much stronger than the necessary prime-pair
consequence, which allows either sign and asks only for a
lower bound on a subsequence. The following result describes
the arithmetic quantity behind both directions.

\paragraph{The shortfall in the upper half.}
Write $N=L_K$, $\psi(y)=\log L_{\lfloor y\rfloor}$ and
$\vartheta(y)=\sum_{p\le y}\log p$. The logarithmic shortfall
of the product of primes in $(K/2,K]$ relative to $\sqrt N$ is
\[
 \Delta_K=\tfrac12\psi(K)-\vartheta(K)+\vartheta(K/2).
\]
Littlewood's oscillation theorem implies that $\Delta_K$
takes both signs with magnitude at least a constant times
$\sqrt K\log\log\log K$ infinitely often. When the product
falls short, the cost depends on which primes below $K/2$
can make up the difference. For $1/3\le x\le5/12$ put
\[
 \mathcal P_K(x)=
 \sum_{\substack{K/3<p\le xK\\ p\ {\rm prime}\\
             2p-1\ {\rm or}\ 2p+1\ {\rm prime}}}\log p,
 \qquad \mathcal D_K(x)=\Delta_K-\mathcal P_K(x).
\]

\begin{proposition}\label{prop:shortfall}
Fix $x\in[1/3,5/12]$. Along any sequence $K\to\infty$,
\begin{align*}
 \mathcal D_K(x)/\log K\to+\infty
    &\quad\Longrightarrow\quad \liminf c_K\ge2\sqrt{1+4x},\\
 \mathcal D_K(x)\le-300\log K
    &\quad\Longrightarrow\quad \limsup c_K\le2\sqrt{1+4x}.
\end{align*}
If $\Delta_K\le-300\log K$, then $c_K\to2\sqrt2$ along
that sequence.
\end{proposition}

\paragraph{Where the constants come from.}
Two probabilities force each equal-mass partition to obey
integer congruences. From these partitions we extract integers
$s_j$ such that $\gcd(i,j)$ divides $s_i-s_j$. After subtracting
a common affine function, the deviations $f_j$ are bounded
on a fixed upper fraction of the interval. In this discussion $g$ denotes a step budget, replacing the
earlier notation for $r/\pi(K)$. Two nonnegative budgets
$(g,\lambda)$, written $(\gamma,\beta-\gamma)$ in the lower
bound, constrain the changes
\[
                  -gK\le j f_{j-1}-(j-1) f_j\le\lambda K .
\]
If $g+\lambda$ stays below $8/3$ by a fixed amount, each
budget must be at least $1-o(1)$. For the limiting budgets
below, the construction uses at most
$(2\sqrt{g+\lambda}+o(1))\sqrt{KN}$ policies.

With enough upper-half primes, isolated changes of height
one suffice, giving $g=\lambda=1$ in the limit. A prime $p$
just above $K/3$ also has a multiple $2p$ to account for.
An isolated deviation of height two there costs about $4p/K$
in each direction. This gives the unconditional upper bound
with $g=\lambda=4/3$. If one of $2p-1,2p+1$ is prime, it can
carry a deviation of height one, splitting one large change
into two. Choosing the sign appropriately always puts the
larger change on the same side. This gives $g=4x$ and
$\lambda=1$ when the contributing primes are at most $xK$.
In particular $1+4/3=7/3$.

The converse is the rigidity step. Below a combined budget
of $8/3$ by any fixed amount, $|f_j|\le2$ on $[2K/3,K]$
apart from a bounded number of positions at the right endpoint.
Away from these exceptions, for $K/3<p\le K/2$ prime,
$f_{2p}\ne0$ forces a nonzero deviation at a neighboring
index, which must be prime. Appendix~\ref{sec:oscillation} proves the
proposition and Theorem~\ref{th:oscillation}.

\section{Open questions}

How fast does $S(K)/K^2$ grow? In particular, can we bound
this ratio by a polylogarithmic function? By Theorem~\ref{th:static}
it would suffice to construct a list of $K(\log K)^{O(1)}$
numbers supplying $j-1$ disjoint sums of $1/[j(j-1)]$
for every $K/2<j\le K$. The construction in
Appendix~\ref{sec:projective} supplies arbitrary inputs,
a stronger requirement. A shorter list might exploit the
particular denominators forced by paging.

For a budget of $r$ probability values, how far beyond
$\pi(K)(\log K)^{1/10}$ does \eqref{eq:main-slope} hold?
At the other end of the range, Proposition~\ref{prop:shortfall}
relates the two-probability problem to prime pairs. For fixed
$x\in[1/3,5/12]$, how does $c_K$ behave when the arithmetic shortfall
$\mathcal D_K(x)$ is $O(\log K)$? At $x=1/3$ this case occurs infinitely
often, since $\Delta_K$ changes sign infinitely often and
each step changes it by at most $O(\log K)$.

\appendix
\section{Exact assignment on shrinking lists by place value}
\label{sec:radix}
We prove the following form of the compression bound. The lists
may differ even at initialization. In particular the result does
not require that they arise from paging.

\begin{theorem}\label{th:radix}
For all integers $K\ge2$, $b\ge1$, there are positive integer label
weights of sum $b$, numbering
\[
 O\left(K^2\left(1+\frac{\log b}{\log K}\right)\right),
\]
admitting a causal assignment on shrinking lists of initial size $K$.
The load at any page is at most $\lceil b/j\rceil$ when the lists
have size $j$. The same weights allow any nonnegative integer
capacities $U_j(x)$ revealed at the current step with
\[
 U_K(x)\ge 0.9 b/K,\quad
 U_j(x)-U_{j+1}(x)\ge 0.9 b/(j(j+1)),\quad
 \sum_{x\in J}U_j(x)\ge b\quad(|J|=j).
\]
The tests concern only pages still in some list.
All constants are absolute.
\end{theorem}

A layer of $O(K^2)$ labels buys a factor of order $K$
in precision. The obstacle is that a
capacity left after assigning heavier labels need not be divisible
by the next denomination. We use many different sizes at each
place value. Pairs of complementary sizes can change which page
gets an extra unit without changing their combined weight.

\subsection{Exact packing with individual eligibility lists}
For the following lemma, a type describes a size. Several types
can have the same size. Jobs of one type can have different lists.
All bin sets can be taken finite by restricting to the lists and
any specified bins. We assume at least $j$ bins.

\begin{lemma}\label{lem:exactpack}
Let $j\ge1$ and $R\ge2$ be integers. There are $N\ge10^{11}j$
types, with an even number $N/R$ of types of each size
$2R,2R+1,\ldots,3R-1$. Write $s_a$ for the size of type $a$ and
$m_a$ for its job count. Each job can go to any one of its own
$j$ eligible bins. Write $M=\sum_a m_a s_a$.
Suppose the integer capacities $A_x$ satisfy
\[
 A_x\ge100NR/j,\qquad
 \sum_{x\in S}A_x\ge M+\sum_{a:m_a=0}s_a
 \quad\text{for every set $S$ of $j$ bins}.
\]
Then all jobs can be assigned intact within the capacities.
\end{lemma}

\begin{proof}
Write $D=\sum_{a:m_a=0}s_a$ and $y(S)=\sum_{x\in S}y_x$
for a load vector $y$.
If $D\ge3jR$ we will simply reserve a rounding allowance of
$3R$ per bin. In the rest of this paragraph and the pair selection below assume
$D<3jR$. Take a set $P$ of one job of every present type.
It has at least $N-2j$ jobs. Let $G$ be the set of bins missed
by at most $0.001N$ jobs in $P$, and put $g=|G|$.
Counting eligibilities gives $g\le1.01j$.

We will round an assignment of divisible jobs, leaving room
for a rounding loss of $3R$ at each bin outside $G$.
If $g<0.9j$ we can leave this room at every bin.
For $g\ge0.9j$ we first set aside pairs of jobs to make exact
corrections inside $G$.

\paragraph{Selecting pairs when $g\ge0.9j$.}
There is a subset $W\subset P$ of size between $0.05N$ and
$0.08N$ such that each bin outside $G$ is missed by at least
$10^{-5}N$ jobs of $W$. Indeed select each job independently with
probability $1/16$. Chebyshev's inequality bounds the probability
of violating the size condition by $1000/N$. For a bin missed by
$u>0.001N$ jobs of $P$, the probability that fewer than $u/32$
of these belong to $W$ is at most $64/u$. Only $25j$ bins can
be eligible for at least $0.04N$ jobs of $P$. All other bins
satisfy the claim automatically given the size condition.
The union bound proves existence.

Pair all types in advance so the two sizes in a pair sum to
$5R-1$, using even multiplicity at a possible middle size.
Discard any pair with an absent type, a job in $W$, or a job
missing more than $0.05g$ bins of $G$. At most $0.02N$ jobs
satisfy the last condition, by counting missed incidences.
Keep the representative jobs in the remaining pairs as a pool.
The number $p$ of pairs is at least
$N/2-2j-0.08N-0.02N\ge0.39N$.
Reserve $p$ slots for pairs as evenly as possible among the bins
of $G$, deducting $5R-1$ per slot. This fits the capacities
since even $\lceil p/g\rceil(5R-1)< 10NR/j$.
We have not yet committed any particular pair to any slot.

\paragraph{Assigning the remaining jobs in units.}
When $D\ge3jR$ put $G=\varnothing$, use no pairs and reserve
$3R$ in every bin.
Otherwise use the pairs and slots above if $g\ge0.9j$, and no
pairs if $g<0.9j$. In the latter case set $W=P$. Reserve $3R$
outside $G$, or everywhere if $g<0.9j$.
Start $y$ at the slot weights plus these rounding allowances.
This fits by the lower bound on $A_x$.
Call a bin blocked when its load equals its capacity.
If $J$ consists of $j+t$ blocked bins, $t\ge0$, the
hypotheses give
\[
               y(J)\ge M+D+100NRt/j .
\]

Send the remaining jobs to eligible bins, one unit at a time,
allowing a job to split. From a job still needing a unit, reach
all its eligible bins, from each reached bin all jobs currently
sending a positive amount there, and repeat. A path to an unblocked
bin lets us augment by one, rerouting one unit at every intermediate
bin without changing its total. Thus only the last coordinate of
$y$ increases. Pool jobs and allowances are fixed during this step.

If augmentation fails, all reached bins are blocked.
Their set $J$ has size $j+t$ for some $t\ge0$. Every ordinary
job sending mass into $J$ has its whole list there. In particular
the starting job has its whole list in $J$ and still lacks at
least one unit. If $D\ge3jR$ this gives
$y(J)<M+3R(j+t)\le M+D+2NRt/j$, a contradiction.

Otherwise put $r=|J\setminus G|$ and let $e$ count jobs of $W$
with an option outside $J$. Each of these $r$ bins is missed
by at least $10^{-5}N$ jobs of $W$. A job confined to $J$ misses
just $t$ of its bins, and any other job misses at most $j+t$.
Thus $10^{-5}Nr\le Nt+je$. No part of the $e$ escaping jobs is
counted in $J$, saving at least $2Re$ units in addition to the
unassigned unit of the starting job. Since
\[
 2NRt/j+2Re\ge2\cdot10^{-5}NRr/j ,
\]
the savings and the allowance for $t$ extra bins together cover
$3Rr$, and even $3R(j+t)$ if $g<0.9j$ since then $r\ge0.1(j+t)$.
This gives $y(J)<M+D+2NRt/j$, again contradicting the capacity bound. Hence all augmentations succeed.

Use the resulting vector $y$ as upper capacities.
It includes the slot weights and the rounding allowances.
It remains to assign intact jobs with loads bounded by $y$.

\paragraph{Rounding.}
Use the slot rounding of Shmoys and Tardos
\cite{ShmoysTardos1993}. At each bin sort its job fractions
by decreasing size, measuring a fraction by the fraction of a job,
and cut into unit slots with possibly one partial last slot.
The fractional matching to these slots is a convex combination
of integral matchings covering every job and every full slot,
by bipartite matching integrality. Choose one for which the
total weight assigned to $G$ does not exceed its fractional value.
At each bin the change in either direction is at most $3R$.
Indeed every job assigned to a slot after the first is at most
the preceding full slot's fractional weight. Conversely each
slot's fractional weight after the first is at most the size
of the job assigned to the preceding full slot.
This finishes both cases without a pool.

\paragraph{Exact correction.}
In the case with a pool let $z_x$ be the rounded load including
reserved slots. Inside $G$ there are no rounding allowances, so
$|z_x-y_x|\le3R$ and the choice of matching gives
\[
 \sum_{x\in G}(z_x-y_x)_+\le\sum_{x\in G}(y_x-z_x)_+ .
\]
All terms are integers. Thus we can redistribute the overload
within $G$ by integer changes summing to zero, each of magnitude
at most $3R$.

Order the bins of $G$ so all prefix sums of the changes have
magnitude at most $3R$, always taking the next change of opposite
sign to the running sum when nonzero. Route each prefix imbalance
across the corresponding adjacent pair of bins. Each required
transfer splits into at most nine positive integers
$k\le\lfloor R/2\rfloor$. Thus at most eighteen slots at any
bin are needed, fewer than $\lfloor p/g\rfloor$.

For each such transfer choose two unused complementary pairs
all four of whose jobs are eligible at both bins. Choose one job
from each pair with sizes differing by $k$. Put one pair at each
bin and exchange those two jobs, with the larger going to the
receiving bin. To check availability, at least $0.77N$ types
remain usable at both bins. Indeed we started with $2p\ge0.78N$,
lose at most $0.004N$ types to the two lists of exclusions
including partners, and use at most $36g$ types in all transfers.
Between sizes $s$ and $s+k$ match corresponding copies for
$2R\le s<3R-k$. This gives at least $N/2$ candidate ordered
pairs with distinct first and distinct second coordinates.
Each unavailable type spoils at most two candidates.
We may choose the copy matching to avoid complementary partners
when these two sizes are complementary, by a cyclic shift of
the even multiplicity. Hence a suitable choice exists.

Finally assign the unused pairs to the remaining slots, without
exchanges. Every pair is allowed at at least $0.9g$ bins. Each
bin still has between $\lfloor p/g\rfloor-18$ and $\lceil p/g\rceil$
slots, so each pair sees more than half the remaining slots.
Each slot in turn sees more than half the remaining pairs since
at most $0.001N$ pairs are excluded at its bin and at most
$18g$ pairs have been used. Hall's theorem gives a perfect matching.
The slot weights and the prescribed transfers now give exactly the
claimed loads.
\end{proof}

\subsection{Maintaining the capacities through deletions}
\begin{proof}[Proof of Theorem~\ref{th:radix}]
Take $B=10^{11}K$, $c=10^5$ and $C=10^9$.
The constants are chosen for simple inequalities.
If $b<4CKB$, use $b=O(K^2)$ unit labels. Assign each unplaced label to any eligible
page with room. Otherwise its $j$ options already hold at least
$b$ units, although the label is still unassigned. Capacities
never decrease. For $b\ge4CKB$ take $m$ largest with $b\ge4CKB\cdot B^m$.

\paragraph{Choosing the labels.}
Layer $i$, $0\le i\le m$, uses place value $B^i$.
In units of this place take the sizes of Lemma~\ref{lem:exactpack}
with parameter $R_i$ and $N_i=2R_i\lceil B/(2R_i)\rceil$ types.
Thus $B\le N_i\le3B$ whenever $2\le R_i\le B$.
Use at least $c(K+1)$ labels per type.
For $i<m$ put $R_i=B$. Starting at $i=0$, take the
minimum allocation and add between zero and $B-1$ further
labels of size $2B+1$ in these units, so that the remaining
budget is divisible by $B^{i+1}$. Here and below every label
chosen is charged against the budget. Each lower layer uses
at most $20cKB^2$ in its own units.
The remaining budget in top units is therefore an integer $q$
with
\[
 (4C-40c)KB\le q<4CKB^2.
\]
Set $R_m=\min\{B,\lfloor q/(CKB)\rfloor\}$, so $2\le R_m\le B$
and $CKBR_m\le q\le 4CKBR_m$.
The minimum allocation at this layer costs at most $14cKBR_m$.
The remainder exceeds $4R_m^2$, so it is a nonnegative integer
combination of $2R_m$ and $2R_m+1$.
Indeed one can use the remainder modulo $2R_m$ as the number
of larger coins. Thus every layer uses $O(KB)$ labels.

\paragraph{Counting excess labels.}
Regard every page as already holding $c$ copies of each type.
For type $a$ in layer $i$, write $s_{ia}$ for its size in that
layer's units, $n_{ia}$ for its label count and $h_{ia}(x)$
for the number currently assigned at $x$. The excess at $x$ is
$(h_{ia}(x)-c)_+$. Charge the page the virtual load
\[
 P(x)=\sum_{i,a} B^i s_{ia}\max\{c,h_{ia}(x)\},
\]
an upper bound on its true load. Define the common contribution
$C_i=c\sum_a s_{ia}$ in layer units.
For lists of size $j$ we maintain
\[
 P(x)\le u_j(x),\qquad
 \sum_x(h_{ia}(x)-c)_+\le n_{ia}-jc
 \quad\text{for each type}.
\]

Here $u_j(x)$ denotes either $\lceil b/j\rceil$ or the given
$U_j(x)$. Initially let $j=K$ and start empty. At later steps remove all
displaced labels before making any insertions. In every layer,
as long as an unassigned label has an eligible page holding fewer
than $c$ labels of its type, assign it there. Such insertions have
no virtual cost. Every remaining label will now increase the
excess wherever assigned.
For each type let $e_{ia}$ denote the present total excess and
$m_{ia}$ the remaining number to assign. Then
\[
 e_{ia}\le n_{ia}-(j+1)c,\qquad
 e_{ia}+m_{ia}\le n_{ia}-jc.
\]
The first follows from the preceding lists, or from initialization.
For the second, if a label remains, its $j$ eligible pages each
contain at least $c$ labels of the type. This already accounts
for $jc$ assigned labels besides the excess. In particular
\begin{equation}\label{eq:digitgap}
 n_{ia}-jc-e_{ia}-m_{ia}\ge(c-m_{ia})_+ .
\end{equation}
These inequalities guarantee the excess invariant after insertion
regardless of the remaining choices.

\paragraph{Assigning from the top down.}
Write $D_i=(100N_iR_i+1000B)/j$ and $D_{-1}=0$. Before assigning the
remaining jobs at layer $i$ we require
$u_j(x)-P(x)\ge B^i D_i$ everywhere. At the top on a shrinkage,
the capacity increase alone suffices, since
\[
 u_j(x)-u_{j+1}(x)\ge 0.9 b/(j(j+1))-1
 \ge 0.9 B^m CKBR_m/(j(j+1))-1\ge B^m D_m .
\]
At initialization the common load in top units is at most
$9cBR_m+18cB$, using the geometric series over lower layers.
This leaves enough space since $u_K(x)/B^m\ge 0.9 CBR_m$.

Give each page integer capacity in the current units
\[
 A_x=\left\lfloor \frac{u_j(x)-P(x)}{B^i}-D_{i-1}/B\right\rfloor.
\]
Since $D_{i-1}/B+1\le1000B/j$, we have
$A_x\ge100N_iR_i/j$. Respecting this capacity leaves the
required space for the next layer.

To check the other packing hypothesis, take any $j$ pages.
In their total virtual load each higher layer costs at most
its entire budget by the excess invariant. The current layer
costs at most $jC_i+\sum_a s_{ia}e_{ia}$ in its own units.
By \eqref{eq:digitgap} its remaining budget covers all jobs
to insert and at least one copy of every missing type.
At each lower layer $\ell$ the entire virtual charge on these
pages leaves at least $C_\ell$ unused in its own units.
Indeed, the first bound on $e_{\ell a}$ gives
\[
 \sum_a s_{\ell a}(n_{\ell a}-jc-e_{\ell a})
                \ge c\sum_a s_{\ell a}=C_\ell .
\]
Since the capacities $u_j(x)$ on these pages sum to at least $b$,
it remains only to cover the subtractions and floors.
For $i\ge1$ already the next lower layer supplies
\[
 C_{i-1}/B\ge 2cB\ge j(D_{i-1}/B+1),
\]
using $N_{i-1}\le3B$ and $R_{i-1}=B$.
At layer zero there is no subtraction and the capacities are
already integers. Lemma~\ref{lem:exactpack} applies at every
layer. This proves both invariants, including the final capacity
at layer zero. Choices can be fixed by a public order since
only current lists and assignments are used. Finally
$m\le\log b/\log B$, proving the claimed count.
\end{proof}

\section{Disjoint sums from projective space}\label{sec:projective}

We give the upper bound for unrestricted probabilities. The
construction works for arbitrary inputs. Its storage is a list
of fixed linear forms in those inputs, and all the decoding
operations are additions.

\begin{theorem}\label{th:projective}
For all sufficiently large $k$, put $m=\log_2 k$ and
\[
                 R(k)=2^{\sqrt m(\frac12\log_2m-0.079)}.
\]
There is an integer matrix with $k$ columns and at most $kR(k)$
rows in which each unit vector is a sum of rows in $k$ pairwise
disjoint ways. Each sum uses at most $R(k)$ rows.
\end{theorem}

The integer identities hold in any abelian group. In particular,
using $k=K$ and padding $d_2,\ldots,d_K$ with one zero gives a
signed dictionary. All estimates below have a fixed positive
slack in the coefficient of $\sqrt m$, enough to absorb the
constant in Theorem~\ref{th:static}. This gives
$S(K)\le K^2R(K)$.

\subsection{One address per line}

Let $Q$ be an odd prime. Suppose that for $k$ nonzero linear
functionals $a_i$ on $G=\mathbb F_Q^n$ we have subspaces
$H_i$ of dimension at most $t$ such that
\begin{equation}\label{eq:ann}
        a_i(H_i)=0,\qquad a_j(H_i)=\mathbb F_Q\quad(j\ne i).
\end{equation}
Let $\chi$ be the quadratic character of $\mathbb F_Q$,
extended by $\chi(0)=0$. For inputs $v_i$ write
\[
              W_x=\sum_{i=1}^k \chi(a_i(x)) v_i.
\]
Since $W_{\lambda x}=\chi(\lambda)W_x$ for $\lambda\ne0$,
one representative per one-dimensional subspace suffices
if we allow signs. This uses $(Q^n-1)/(Q-1)$ positions.
The character table on projective points and hyperplanes is
classical in the theory of weighing matrices
\cite{Berman1978,GoldbergerDula2024}. Here we need a subset
of its columns for which each column can be isolated by
many short, disjoint sums.

Fix a requested input $i$. The affine hyperplane $a_i(x)=1$
is a union of $Q^{n-1}/|H_i|$ cosets of $H_i$. On each of them
\[
                     \sum_{h\in H_i} W_{x+h}=|H_i|v_i.
\]
Every other summand cancels by \eqref{eq:ann} and
$\sum_{y\in\mathbb F_Q}\chi(y)=0$. Crucially, two different
points of the entire hyperplane never use the same stored
position. If $x,\lambda x$ both belong to it, then $\lambda=1$.
Thus passing to lines preserves disjointness, within each
sum and across all sums for this input.

For real inputs, replace $v_i$ by $v_i/|H_i|$. For integer
identities use two such tables over distinct primes, with
subgroup orders $h_i,h_i'$ for input $i$. Take integers
$b_i,b_i'$ with $b_ih_i+b_i'h_i'=1$. Use $b_iv_i$ and
$b_i'v_i$ as the inputs to the respective tables and pair
their recoveries. Storing both signs of every representative
turns them into ordinary sums. It thus suffices to construct
\eqref{eq:ann} with $Q^{n-1}\ge kQ^t$, controlling the two
costs $Q^{n-1}/k$ and $Q^t$.

\subsection{Many ways to round a vector}

All logarithms in the rest of this section have base two.
We construct the tests in a lattice $\Lambda$ and the
functionals in its dual
$\Lambda^*=\{a:\langle a,w\rangle\in\mathbb Z\ (w\in\Lambda)\}$.
We need many choices of each test because eventually we will
want them all to vanish at a common translate of their point.
The next lemma gives the requisite number of choices in a
ball, even if we prescribe a thin slab through its center.

\begin{lemma}\label{lem:volround}
Let $n$ be a sufficiently large even integer, $\delta=1/\sqrt{\log n}$ and
$\ell$ a prime in $[n^8,2n^8]$. There exists a lattice
\[
 \sqrt\ell\,\mathbb Z^n\subseteq\Lambda\subseteq
 \ell^{-1/2}\mathbb Z^n,\qquad 2^{-o(n)}\le\det\Lambda\le1
\]
such that for every $v\in\mathbb R^n$ and any two unit vectors,
at least $2^{n+2n\delta}$ points $w\in\Lambda$ satisfy, for both choices of $u$,
\[
  \|w-v\|\le c,\qquad |\langle w-v,u\rangle|\le\eta c,\qquad
  c=(1+5\delta)\frac{2\sqrt n}{\sqrt{2\pi e}},\quad
  \eta=2\delta .
\]
Here and below the norm is Euclidean.
\end{lemma}

\begin{proof}
Put $h=\ell^{-1/2}$. Choose a uniform subspace $C$ of dimension
$n/2$ in $\mathbb F_\ell^n$, and take
$\Lambda_0=h(C+\ell\mathbb Z^n)$, of determinant one.
Translate it by an independent uniform element of
$h\mathbb Z^n/\sqrt\ell\,\mathbb Z^n$. In the ball about zero of
radius $R=(1+4\delta)2\sqrt n/\sqrt{2\pi e}$, consider the points
of $h\mathbb Z^n$ selected by this random affine lattice.

Each point has selection probability $h^n$, and two distinct
points have nonpositive covariance. Indeed they are distinct
modulo the period lattice, since $2R<\sqrt\ell$, and conditional
on the first being selected the other has probability
$(\ell^{n/2}-1)/(\ell^n-1)\le h^n$. By comparison with cubes
of side $h$ and by Stirling's formula, the expected count is
\[
       \mu=(1+o(1))\operatorname{vol}(B_R)
                    \ge 2^{n+5n\delta}.
\]
The comparison changes the radius by at most $h\sqrt n/2$.

For the selected points put $T=\mu^{-1}\sum_x xx^\top$.
Sign and coordinate symmetries give $\E T\preceq R^2 I/n$.
Splitting each entry into positive and negative contributions
and using the covariance bound gives
$\operatorname{Var}(T_{ij})\le4R^4/\mu$.
Except with probability $O(n^6/\mu)$, the count is at least
$\mu/2$ and all entries of $T-\E T$ have magnitude at most
$R^2/n^2$, by Chebyshev's inequality. Then
$T\preceq 2R^2I/n$. For each direction $u$, the number of
selected points outside $|\langle x,u\rangle|\le\delta R$
is at most $2\mu/(n\delta^2)$. Thus at most $4\mu/(n\delta^2)=o(\mu)$
points fail at least one of any two slab conditions.

Fix $C$ with at most $2^{-\Omega(n)}$ of the translations
failing this conclusion. Choose $J=O(\log n)$ independent
uniform translations in the same finite group. At any fixed
grid center the probability that all fail is
$2^{-\Omega(nJ)}$. A union bound over the $\ell^n$ centers
modulo the period shows that a suitable choice works everywhere.
Adjoin the $J$ translation vectors to $\Lambda_0$ as generators.
The resulting lattice contains all the chosen translates
and has index $[\Lambda:\Lambda_0]\le\ell^J=2^{o(n)}$.
Moving a real center to the nearest grid point changes either
error by at most $h\sqrt n/2$, proving the lemma.
\end{proof}

\subsection{Separating a point on a sphere}

Assume $\log Q=n(1+O(1/\log n))$ and $t=O(\log n)$.
Take $z_0$ in $[1.75,3.53]$, with its value to be specified.
For the ordinary steps, use the parameters of
Lemma~\ref{lem:volround} and set
\[
 z_{i+1}=z_i^2+\tfrac14,\qquad
 P=(1-10\eta)Q,\qquad R_i=P/(2cz_i).
\]
Take a largest set of points of $\Lambda^*$ of one squared
norm at most $R_0^2$. The dual contains $\sqrt\ell\,\mathbb Z^n$
and lies in $\ell^{-1/2}\mathbb Z^n$. Its covering radius is
at most $\sqrt{n\ell}/2$. The ball thus contains at least
$\det(\Lambda)\operatorname{vol}(B_{R_0-\sqrt{n\ell}/2})$
dual points, by using nearest-point cells of the dual.
There are at most $1+\ell R_0^2$ squared norms. Writing
$r=\log Q$, Stirling's formula gives at least
\begin{equation}\label{eq:sphere-log}
        nr-n\log n+n\log\frac{\pi e}{2z_0}-2r-o(n)
\end{equation}
as a lower bound on the log of the sphere size.

Fix one such point $a$. After $i$ tests we maintain a vector
$e_i$ of norm at most $R_i$ such that every difference
$\Delta=a'-a$ passing the tests satisfies
$\|\Delta+e_i\|=\|e_i\|$. Initially $e_0=a$.
To choose the next test let $u=e_i/\|e_i\|$ (arbitrary unit
vector at zero) and $A_i=c(z_i-1/(4z_i))$. Apply
Lemma~\ref{lem:volround} with center $(A_i+\eta c)u$.
Every candidate $w$ has component in $[A_i,A_i+2\eta c]$
along $u$ and perpendicular component of norm at most $c$.
For any surviving difference,
\[
 |\langle w,\Delta\rangle|
 \le R_i(\|w\|+|\langle w,u\rangle|)
 \le R_i\big(\sqrt{A_i^2+c^2}+A_i+4\eta c\big)<Q,
\]
since $\sqrt{A_i^2+c^2}=c(z_i+1/(4z_i))$. Passing the test
$\langle w,\Delta\rangle=0\bmod Q$ therefore gives exact
orthogonality. Project $e_i$ onto $w^\perp$ to obtain $e_{i+1}$.
This preserves its inner product with $\Delta$ and hence the
sphere identity. The new radius satisfies
\[
            \|e_{i+1}\|\le
            R_i c/\sqrt{A_i^2+c^2}=R_{i+1}.
\]
Once $2R_t<1/\sqrt\ell$, no nonzero difference survives,
regardless of the choices along the path.

\paragraph{Allowing one extra slice in the first test.}
For one step we can shrink the radius faster. In the preceding
argument we required every successful integer inner product
to vanish. Instead, we allow a second value in the first
test and choose the second test so as to reject the whole
extra slice. It still projects the zero slice as before.

Put $z=z_0$, $A=z-0.012/z$ and use
\[
              z_1=Z=z\sqrt{A^2+1}
\]
in place of $z^2+1/4$. Choose the first $w$ at center
$c(A+\eta)u$, $u=a/\|a\|$ (any unit vector if $a=0$).
Until the second test the radius invariant applies only on
the zero slice. The possible values
of $\langle w,\Delta\rangle$ on the sphere lie between
$-R_0c(\sqrt{A^2+1}+A+O(\eta))$ and
$R_0c(\sqrt{A^2+1}-A+O(\eta))$. These bounds lie strictly
between $-2Q$ and $Q$ uniformly in the specified range of $z$.
Hence the only passing values are $0$ and $-Q$. On the
zero slice the projection gives $e_1$ of norm at most
$R_1=R_0/\sqrt{A^2+1}$. The other slice, if present, has
center $d=-e_1-Qw/\|w\|^2$ and squared radius
\begin{align*}
 r_-^2
 &=\|a\|^2-(Q-\langle w,a\rangle)^2/\|w\|^2\\
 &\le R_0^2\left(1-\frac{(2z-A)^2}{A^2+1}+o(1)\right)
   =(0.952+o(1))R_1^2 .
\end{align*}
Here $\langle w,a\rangle\le R_0c(A+2\eta)$ and $Q\ge2czR_0$.

For the second test put $B=Z-1/(4Z)$ and take the rounding
center $c(B+\eta)u_1+\lambda w$, where $u_1$ is a unit vector
along $e_1$, arbitrary in $w^\perp$ if $e_1=0$.
Since $\langle w,d\rangle=-Q$, we can choose
$|\lambda|\le1/2$ to make the inner product of this center
with $d$ equal to $Q/2$ modulo $Q$. Apply the rounding lemma
in directions $u_1$ and $w/\|w\|$ together. The rounding
error changes that inner product by at most
$\eta c(\|e_1\|+Q/\|w\|)=o(Q)$.
For the rounded vector $w'$ put $v=\operatorname{proj}_{w^\perp}w'$.
The variation of its inner product from the center of the
extra slice is at most
\[
 r_-\|v\|\le r_- c(\sqrt{B^2+1}+O(\eta))
 \le\frac Q2\left(\sqrt{0.952}\left(1+\frac1{4Z^2}\right)+o(1)\right)
 <\frac Q2-\Omega(Q),
\]
since $Z^2=z^4+0.976z^2+0.000144>3.5^2$ for $z\ge1.75$.
The entire extra slice therefore fails.
On the zero slice $\langle w',\Delta\rangle=\langle v,\Delta\rangle$.
The vector $v$ satisfies the same component bounds as an
ordinary rounded test, so we project $e_1$ onto $v^\perp$
and obtain $z_2=Z^2+1/4$. All later steps use the original
rule. Neither choice depends on the translation below.

\subsection{A common translation}

Use dual bases to identify $\Lambda/Q\Lambda$ with $G$ and
$\Lambda^*/Q\Lambda^*$ with its linear dual. So far the tests
separate differences. For \eqref{eq:ann} they must also vanish
at the point being isolated. We translate the points together
and then choose a path of tests for each retained point.

For fixed $a$, sample a path by choosing uniformly from the
candidates at each step. For a uniform translation $b$ in the
dual of $G$, let $Z_a(b)$ be the probability over paths that
all the tests vanish at $a+b$. The path law does not depend
on $b$. Clearly $\E_b Z_a(b)\ge Q^{-t}$, since the test
vectors span a space of dimension at most $t$.

Expose two independent paths in succession. Conditional on
all previous choices, the next test lies in their span modulo
$Q$ with probability at most
\[
                  \beta=\frac{n^{O(t)}}{2^{n+2n\delta}} .
\]
Indeed the fine grid coordinates of the candidates, after
division by $h$, each lie in an interval of length
$2c/h=n^{O(1)}<Q$. Reduction of $w/h$ modulo $Q$ identifies
$\Lambda/Q\Lambda$ with $\mathbb F_Q^n$, since
$[h\mathbb Z^n:\Lambda]$ is a power of $\ell\ne Q$. A subspace of dimension at most $2t$ is
determined injectively by some $2t$ or fewer coordinates,
so contains at most $n^{O(t)}$ candidates. If there are $d$
dependent steps, the joint probability over $b$ is
$Q^{-2t+d}$. Successive conditioning gives
\[
 \E_b Z_a(b)^2=Q^{-2t}\E Q^d
     \le Q^{-2t}(1+(Q-1)\beta)^{2t}
     =(1+o(1))Q^{-2t}.
\]
Indeed $\log(Q\beta)\le -2n\delta+O(n/\log n+\log^2 n)$,
so $tQ\beta=o(1)$. By Cauchy--Schwarz a random $b$ works for this point with
probability $1-o(1)$. We may discard $a+b=0$, an event of
probability $Q^{-n}$. Thus one translation works for a
$1-o(1)$ fraction of all points. For each such point, the
span of its chosen tests now satisfies \eqref{eq:ann}, since
all differences are unchanged.

\subsection{Choosing the dimension and the number of tests}

Put $s=\sqrt m$, $L=\log s$. We choose an integer $t$ first
and vary the initial radius with the fractional part lost by
rounding. Set
\[
 b_0=23/25,\qquad a_0=239/125,\qquad
 t=\lfloor\log(s/b_0)\rfloor,\qquad u=s/2^t,\quad z_0=a_0u.
\]
Then $b_0\le u<2b_0$. We claim $\log z_t\ge(1+\kappa)s$
for an absolute $\kappa>0$. We have
$z_2=z_0^4+0.976z_0^2+0.250144>F(z_0)$ for
$F(x)=x^4+0.976x^2+1/4$. Writing $c_0=0.976$ gives
\[
 F''F-(F')^2=-4x^6-2c_0x^4+(3-2c_0^2)x^2+c_0/2<0
 \qquad(x\ge1).
\]
Thus $\log F(a_0u)-4u$ is concave. Both endpoint values are
strictly positive, as one checks by clearing denominators in
\[
 F(a_0 b_0)>D,\qquad F(2a_0 b_0)>D^2,\qquad
 D^{25}>2^{92},\qquad D=321/25 .
\]
By compactness $\log F(a_0u)-4u\ge\epsilon$ for an absolute
$\epsilon>0$. Thus $\log z_t\ge2^{t-2}\log z_2
\ge s+2^{t-2}\epsilon$, proving the claim.

For $A=1+\log(2a_0u/(\pi e))$ and $B=-\log u$ put
\[
 \alpha=(A-B)/2,\qquad
 C=(A+B)/2=\tfrac12\log(4a_0/(\pi e))<-0.079 .
\]
For the numerical inequality one can use $\pi e>8.5395$ and
$85395^{500}>2^{79}76480^{500}$. Fix $\xi>0$ so small that
$C+2\xi<-0.079$. Choose $n$ to be a nearest even integer
to $s(1-\alpha/L)$, and take either of the two largest primes
at most $2^{r_*}$, where
\[
              r_*=\frac{m+s(L+C+\xi)}{n-1}.
\]
The prime number theorem gives $r=r_*+o(1)$ in both cases.
Then $r=s(1+\alpha/L+o(1/L))$, so $2R_t\le Q/(cz_t)$
is exponentially small in $s$. The tests isolate every point.

By \eqref{eq:sphere-log}, the loss in the logarithm of the
retained count relative to $(n-1)r$ is at most
$s(L+A-\alpha+o(1))$. To have enough disjoint sums we need
$tr=s(L+B+\alpha+o(1))$ extra bits. Both constants equal
$C$. Since $(n-1)r-m=s(L+C+\xi+o(1))$, each table has
enough points and enough cosets. Keep any $k$ points in each
table. With the two signs, the two tables together have at
most $(4+o(1))2^{(n-1)r_*}$ rows, and each paired sum reads
at most $2\cdot 2^{tr_*}$ rows. The slack in $C+2\xi<-0.079$
absorbs both factors, proving Theorem~\ref{th:projective}.

\section{Short linear recoveries with bounded coefficients}
\label{sec:sparse-fourier}

We prove Theorem~\ref{lem:reuse}. In paging, a coefficient
of size $h$ on an original input can cost $h$ copies of a
probability. The extra forms are few enough that we can
afford to store binary multiples of them.

We build on the nonrigidity of Fourier matrices
\cite{DvirLiu2020}, using the same source of smooth shifted
primes and the multiplicative groups of the prime fields.
For related nonrigidity results on Kronecker products see
\cite{Alman2021,Kivva2021} and the survey
\cite[Section~7.4]{Xie2022}. Our argument uses triangular
factors and concentration. We need two additional
properties. To limit how often each auxiliary form is read,
we cut a product at its first exceptional intermediate index.
To obtain small integers after clearing denominators, we track
the sizes of all conjugates and prime divisibility of the
same diagonal factors.

\subsection{A product of small Fourier matrices}

Let $m=\log k$, $x=\sqrt m$ and $\alpha=0.297$.
The exponents below leave room for three successive
losses. We use
\[
     2(0.899)-1-\alpha=0.501>0.5008>0.5007>0.5004>1/2
\]
for concentration, counting intermediate indices, and expanding
auxiliary forms over the rationals. By \cite[Lemma~4.5]{DvirLiu2020}, for some absolute $c$
there are at least $x/(\log x)^c$ primes in
$[x/(\log x)^c,x]$ for which every prime power dividing
$p-1$ is at most $x^\alpha$. Take
$\ell=\lfloor x/(\log x)^{c+1}\rfloor$ such primes
and let $Q$ be their product. In particular
$\log Q=m^{1/2+o(1)}$.

Write $\mathcal G=(\mathbb Z/Q\mathbb Z)^n$ and $N=Q^n$,
using the points of Lemma~\ref{lem:sphere} for this composite
modulus. In particular $0\le\log(N/k)\le m^{1/2+o(1)}$.
For each chosen $a$, let $H_a$ be the subgroup generated by
its $t=O(\log m)$ tests in $\mathcal G$. It is a quotient of
$(\mathbb Z/Q\mathbb Z)^t$, so $|H_a|\mid Q^t$. We only need
the character of $a'-a$ to be nontrivial on $H_a$ for every
other chosen $a'$. This is precisely what the lemma guarantees.

Let $F$ be the Fourier matrix on $\mathcal G$, with entries
$\zeta^{\langle a,y\rangle}$ for a primitive $Q$th root
$\zeta$. The Chinese remainder theorem writes $F$ as a
tensor product with one factor for each selected prime in
each coordinate. There are $P=n\ell=m^{1+o(1)}$ factors.
In products over these factors $p$ denotes the associated
prime, counting repetitions. Set
\[
 G=\prod_{\rm factors}(p-1),\qquad
 R=Q\cdot\operatorname{lcm}_{p\mid Q}(p-1),\qquad
 E=\mathbb Q(\zeta_R)
\]
for a primitive $R$th root $\zeta_R$. Thus
$\log R=m^{1/2+o(1)}$, already by bounding the lcm by $Q$.
All matrix entries below belong to $E$.

\paragraph{Passing to the multiplicative group.}
At one prime $p$, let $h=p-1$ and order the addresses by
zero, written $*$, followed by the powers of a generator
$\gamma$ of $\mathbb F_p^\times$. The block on nonzero
addresses has entries $\omega_p^{\gamma^{i+j}}$ with
$\omega_p$ a primitive $p$th root. Writing $F_h$ for the
ordinary Fourier matrix of order $h$, the whole factor is
\[
 X_p D_p X_p^\top,\qquad X_p=1\oplus F_h .
\]
On the frequency indices $D_p$ is diagonal with entries
\[
           h^{-1}\sum_{a=0}^{h-1}
                 \omega_p^{\gamma^a}\omega_h^{-aj},
                     \qquad 0\le j<h.
\]
The three further entries $(*,*),(*,0),(0,*)$ are one,
and all remaining entries are zero. This is Fourier inversion.
In particular $hD_p$ is integral over $\mathbb Z$. Every
conjugate of a diagonal frequency entry has modulus at most
$\sqrt p/h$. For the trivial character the numerator is
$-1$. For a nontrivial character $\chi$ the absolute square
of its Gauss sum is
\[
 \sum_{u\ne0}\chi(u)\sum_{v\ne0}\omega_p^{(u-1)v}=p.
\]
Conjugation only changes the primitive roots.

\paragraph{Symmetric triangular factors.}
By the Chinese remainder theorem again, $F_h$ is a tensor
product of Fourier matrices of orders $u$ the maximal prime
powers in $h$. Use the same coordinates on both sides,
choosing the primitive $u$th root to include the unit
in the resulting pairing. For a primitive $u$th root $\omega$,
put
\[
 L_{ij}=\genfrac[]{0pt}{}{i}{j}_{\omega},\qquad
 \lambda_j=\prod_{a=0}^{j-1}(\omega^j-\omega^a)
                       \qquad (0\le i,j<u),
\]
where the Gaussian binomial is zero for $j>i$. Then
\begin{equation}\label{eq:triangular}
              (\omega^{ij})_{i,j}=L\operatorname{diag}(\lambda_j)L^\top .
\end{equation}
Indeed, the coefficient of $\prod_{0\le a<b}(X-\omega^a)$
in the Newton expansion of $X^j$ is \(\genfrac[]{0pt}{}{j}{b}_{\omega}\).
This follows by multiplying by $X$ and using the recurrence
\(\genfrac[]{0pt}{}{j+1}{b}_q=q^b\genfrac[]{0pt}{}{j}{b}_q+\genfrac[]{0pt}{}{j}{b-1}_q\).
At $X=\omega^i$ the product is
\(\genfrac[]{0pt}{}{i}{b}_{\omega}\lambda_b\) by the product formula for
the Gaussian binomial. By the recurrence these polynomials
have nonnegative integer coefficients summing to $\binom{i}{j}$
for the entry $L_{ij}$. Thus $L$ has algebraic integer entries
and
$|\sigma(L_{ij})|\le\binom{i}{j}\le u^{i-j}$ for every
embedding $\sigma$ and $i\ge j$.

Use these triangular factors in $X_p$, with entry one at
$*$, and take all the tensor products. With $\mathcal L$
lower triangular in each digit, $\Lambda$ diagonal and
$\mathcal D=\bigotimes D_p$, we obtain
\begin{equation}\label{eq:full-factors}
 F=\mathcal L\Lambda\mathcal L^\top\,
          \mathcal D\,\mathcal L\Lambda\mathcal L^\top .
\end{equation}
A nonzero transition of $\mathcal D$ keeps every frequency
except that it may move between $*$ and frequency zero.
The other factors never move between $*$ and a frequency.

\subsection{Which intermediate indices can we keep?}

For an address $z$, write $\Lambda(z)$ for the corresponding
diagonal entry. Count the sum $w(z)$ of all prime-power
digits of all factors, giving $*$ weight zero. In this
subsection $z$ is a uniform address, so the $P$ factors
are independent. Each factor is $*$ with probability $1/p$.
Otherwise its digits are uniform and independent. Put
\[
                     T=m^{0.899}.
\]
For a single factor, both its weight and its contribution
to $\log|\sigma(\Lambda(z))|$ have range
$O(x^\alpha\log^2 x)$. Indeed, there are $O(\log x)$
digits, each below $x^\alpha$, and the absolute values of
the nonzero root differences are between $1/u$ and $2$.

\begin{lemma}\label{lem:regular-address}
There is an integer $C\ge1$ with $\log C=o(m^{0.9})$ and
a set of regular addresses of relative size at least
$1-\exp(-m^{0.5008})$ with the following properties.
For regular $z$,
\begin{enumerate}
\item $|w(z)-\E w|\le T$ and at most $T$ factors are
$*$ or frequency zero,
\item $|\sigma(\Lambda(z))|\le\sqrt G\,e^T$ under every
embedding of $E$,
\item for any other regular $z'$ or for $z'=z$,
$C\Lambda(z)\Lambda(z')/G$ is an algebraic integer.
\end{enumerate}
\end{lemma}

\begin{proof}
For a digit of size $u$, the product
$\lambda_j\lambda_{u-1-j}$ equals $u$ times a root of unity.
Indeed, up to such a factor the two products together give
$\prod_{a=1}^{u-1}(1-\omega^a)=u$. Thus for a uniform digit,
$\E\log|\sigma(\lambda_j)|=\frac12\log u$, giving
$\E\log|\sigma(\Lambda(z))|\le\frac12\log G$ after allowing
for $*$. The expected number of factors equal to $*$ or
frequency zero is $\sum_{\rm factors}2/p=m^{1/2+o(1)}$.
By Hoeffding's inequality the exceptional fraction for
each of the first two conditions, with one embedding fixed,
is at most
\[
 O(1)\exp\left(-\Omega\left(
 \frac{T^2}{P x^{2\alpha}\log^4 x}\right)\right)
     =\exp(-m^{0.501+o(1)}).
\]
Here $2(0.899)-1-0.297=0.501$. This exponent allows a union
bound even over all $[E:\mathbb Q]\le R$ embeddings.

For a prime $l\mid G$ use valuations above $l$ normalized
by $v(l)=1$. A digit of size $u=l^a$ contributes the same
valuation at each such place. In fact for $0<i<u$,
\[
                 v(1-\omega^i)=1/\varphi(l^{a-v_l(i)}).
\]
To see this, the numbers $1-\omega'$ as $\omega'$ ranges
over primitive roots of a given $l$-power order are associates,
by the geometric sum formula in both directions. Their product is $l$.
At all other primes these differences are units. Thus the
contribution per digit lies between zero and $a$, by the
product identity above, and has mean $a/2$.

Let $P_l$ count the factors with $l\mid p-1$, and set
\[
 Z_l=\sum_{\rm factors}\frac{v_l(p-1)}{p},\qquad
 E_l=m^{0.2505}\sqrt{P_l}\log x .
\]
The mean of $v(\Lambda(z))$ is
$(v_l(G)-Z_l)/2$. Each contributing factor has range
$O(\log x)$. By Hoeffding's inequality, except on a fraction
$\exp(-\Omega(m^{0.501}))$, we have
\[
              v(\Lambda(z))\ge(v_l(G)-Z_l)/2-E_l .
\]
Exclude the exceptional addresses for all $l$ and take
$C=\prod_{l\mid G}l^{\lceil Z_l+2E_l\rceil}$.
This proves integrality for every pair of surviving addresses.
We have $\sum_l Z_l\log l=m^{1/2+o(1)}$. Since there are
at most $x^\alpha$ different $l$ and $\sum_l P_l=O(P\log x)$,
Cauchy--Schwarz gives
\[
 \sum_l E_l\log l
  \le m^{0.2505}\sqrt{x^\alpha O(P\log x)}\,\log^2 x
  =m^{0.82475+o(1)}.
\]
Rounding the exponents up adds at most $x^\alpha\log x$ to
$\log C$. The union bound over all exclusions proves the lemma.
\end{proof}

\subsection{Cutting the product and recovering the inputs}

Expand \eqref{eq:full-factors} from a row to a column as
a sum over paths of intermediate addresses. In each triangular
factor update one digit at a time in a fixed order, leaving
$*$ unchanged. These are exact tensor factorizations with
identity matrices on the other digits. There are
$J=O(P\log x)$ digit updates per triangular factor.

Cut each path at its first nonregular address, testing the
initial address and the address after every update, including
the diagonal and middle factors. Index a cut by its position
and address. Let $A_0$ give the sums of the weights of the
prefixes ending at each first cut, and $B_0$ the sums of
unrestricted suffixes from the cut to the final column.
The test that this is the first cut involves only the prefix.
The uncut paths give a matrix $S$, and
\[
                    F=A_0 B_0+S.
\]
The number of columns of $A_0$ is at most
\[
          O(J)N\exp(-m^{0.5008})\le k\exp(-m^{0.5007})
\]
by Lemma~\ref{lem:regular-address} and the bound on $N$.

\paragraph{How many prefixes can meet one address?}
In a triangular factor the weight changes monotonically.
Through the first cut, the total change in a single factor
is at most $2T+x^\alpha$. This allows the last update to
leave the regular set. Fixing either endpoint of this part
of the path, the changes of the digits determine the other
endpoint and the intervening path. The number of choices
is at most
\[
           \binom{J+\lceil 2T+x^\alpha\rceil}{J}
                    =\exp(O(T\log m)).
\]
At the middle factor $\mathcal D$ there are at most $2^T$
choices, since the set of positions occupied by $*$ or
frequency zero does not change on a nonzero transition.
This also bounds reverse enumeration from a cut at the end
of that factor. There are only four triangular factors and
$O(J)$ possible stopping positions. Hence every row and
column of both $A_0$ and $S$ has at most
$\exp(o(m^{0.9}))$ nonzeros. The same estimate counts the
paths contributing to one entry. No sparsity of $B_0$ is
needed.

\paragraph{How large are the coefficients?}
Along an uncut path the two diagonal factors multiply to
an algebraic integer multiple of $G/C$. The sole possible
denominator from $\mathcal D$ is $G$. Thus $CS$ is integral
over $\mathbb Z$. Every conjugate of a middle entry along
this path has modulus at most
\[
              \frac{\sqrt N}{G}\,x^T,
\]
using the Gauss sum bound except at the at most $T$ special
positions. The diagonal factors together cost at most
$G e^{2T}$. The triangular factors cost $\exp(O(T\log x))$
by the bound following \eqref{eq:triangular} and monotonicity.
Summing over paths proves
\begin{equation}\label{eq:small-sparse}
      \max_{\sigma,i,j}|\sigma((CS)_{ij})|
                         \le \exp(m/2+o(m^{0.9})).
\end{equation}

For the cut paths we need only a polynomial bound on the
number of bits. Both $GA_0$ and $GB_0$ have entries in
$\mathbb Z[\zeta_R]$ by the displayed factors. All their
entries can be written as sums of powers of $\zeta_R$ with
integer coefficients of $m^{O(1)}$ bits. Indeed each factor
has such an expression with sum of absolute coefficients
at most $\exp(m^{O(1)})$, by the binomial bound, the root
products and the formula for $D_p$. There are polynomially
many layers and at most $N^{O(J)}$ paths. Reducing exponents
modulo $R$ preserves the bound.

\paragraph{Integer recovery.}
Extend the vector $v$ of formal inputs by zeros off the
selected points. Write
\[
     CFv=(CGA_0)(GB_0 v)/G^2+CSv .
\]
Expand each entry of $(GB_0v)/G^2$ as a sum of $R$ powers
of $\zeta_R$ times rational linear forms, using any one of
the expressions just constructed. Store the forms. We do
not need the powers to be linearly independent. The number
of added forms is at most $Rk\exp(-m^{0.5007})$, less than
$k\exp(-m^{0.5004})$.

For every coset $W$ of $H_a$, character orthogonality gives
\[
 \frac{Q^t}{|H_a|}\sum_{y\in W}
       \zeta^{-\langle a,y\rangle}(CFv)_y=C Q^t v_a.
\]
Take the trace from $E$ to $\mathbb Q$ coefficient by
coefficient. The right side is $Dv_a$ with
$D=[E:\mathbb Q]C Q^t$ and $\log D=o(m^{0.9})$.
The multiplier $Q^t/|H_a|$ is an integer. On the left, the
coefficients of the added forms are traces of algebraic
integers involving $CGA_0$, the phases and the powers of
$\zeta_R$. They are integers of $m^{O(1)}$ bits. The
coefficients on the original inputs are integers as well.
By \eqref{eq:small-sparse} their magnitudes are at most
$[E:\mathbb Q]Q^t\exp(m/2+o(m^{0.9}))$, as required.

Finally repeat the coset partition at most $1+Q^t$ times
to obtain $k$ recoveries, since $N\ge k$. Each recovery
uses at most $Q^t$ rows and each row occurs once per
partition. The row counts of $A_0,S$ bound recovery length
after expansion into $R$ coordinates, and their column
counts bound how often a single form is read. All the
extra factors have logarithm $o(m^{0.9})$. This proves
Theorem~\ref{lem:reuse}.

\section{Bounds on the support with few probability values}\label{sec:fixed}

We prove Theorem~\ref{th:fixed} here. Write $A=\log K$,
$N=L_K$ and $R=(N/K)^{1/r}$ as in the theorem. We use
two estimates from prime number theory. Write
$\psi(x)=\log L_{\lfloor x\rfloor}$ and
$\vartheta(x)=\sum_{p\le x}\log p$ over primes. We use
$\psi(x),\vartheta(x)=x+O(x/\log^2 x)$ and
$\sum_{n\le x}\Lambda(n)/n=\log x+O(1)$, where
$\Lambda(p^a)=\log p$ for $a\ge1$ and $\Lambda$ vanishes
elsewhere. The second estimate follows by partial summation
from the first. All constants in this appendix are absolute.

\subsection{Divisibility across different numbers of pages}

Take a balanced tree as in Section~\ref{sec:pg-obstruction}. Write $M_i$ for the total number of
labels of value $i$ in the distribution, $M=\sum_i M_i$
and $H=M/K$. Use zero counts to pad to $r$ coordinates.
We have $M\ge K(K-1)$ from the transfers at the root.
For $3K/A<r\le K$ this already suffices, since
$R\le K^{1/3+o(1)}$. Otherwise set
\[
                T=\min(r,\lfloor A/10\rfloor).
\]
We may assume $H\le\sqrt r\,R T$, since the claimed lower
bound holds otherwise.

\paragraph{Short relations.}
At one node of each size $j\ge K/(3T)$ take the partition
of all labels into $j(j-1)$ transfers obtained by considering
every possible deletion. Let $v_j$ be a shortest row of counts
and $\bar v_j$ the mean of the shortest half. Each evaluates
to $1/[j(j-1)]$ on the vector of probabilities, and
\[
  \|v_j\|_1\le M/[j(j-1)],\qquad
  0\le\bar v_{j,i}\le 2M_i/[j(j-1)] .
\]
Let $V$ be the rational span of all integer rows of
$\ell_1$ norm at most $100T^2H/K$ evaluating to zero.
Every row used in the mean has length at most $2M/[j(j-1)]$,
so $\bar v_j-v_j\in V$.
For a positive integer $\ell$ with $\ell j\le K$,
\[
          v_j-\ell\sum_{a=\ell(j-1)+1}^{\ell j}v_a\in V .
\]
Indeed its evaluation is zero by telescoping and its length
is at most $2M/[j(j-1)]$ by the same identity.
The quotient $\mathbb Z^r/(V\cap\mathbb Z^r)$ is free
abelian, since $V\cap\mathbb Z^r$ is saturated. In it the
class of $v_j$ is divisible by every $\ell\le t$ when
$j\le K/t$, hence by $L_t$.

\paragraph{How many directions does this give?}
Fix $1\le t\le T$ and put $n=\lfloor K/t\rfloor$.
For $\lfloor n/2\rfloor<j\le n$ choose an integer row $w_j$
such that $L_t w_j-v_j\in V$. Let $U_t$ be the span of $V$
and the rows
\[
        z_j=jw_j-(j-2)w_{j-1}
                \qquad(\lfloor n/2\rfloor+2\le j\le n).
\]
These rows evaluate to zero. By the recurrence,
$U_t+\mathbb Q v_n$ contains every $v_j$ in the interval.
Begin with a basis from the short generators of $V$, extend
it with the $z_j$ to a basis of $U_t$, and append
$(n-1)v_n$, of value $1/n$. Write $b=1+\dim U_t$.
For any nonzero maximal minor $\Delta_t$ of this integer
matrix, Cramer's rule gives
\[
                    L_n\mid n\Delta_t .
\]
In fact $n\Delta_t/[j(j-1)]$ is integral throughout the
interval. These products $j(j-1)$ have least common multiple
$L_n$ by coprimality and because every prime power up to $n$
has a multiple in the upper half.

To bound the same minor, replace $z_j$ by
$(j\bar v_j-(j-2)\bar v_{j-1})/L_t$ and $v_n$ by $\bar v_n$.
Each change lies in $V$ and hence preserves the minor.
The replacements need not be integral.
Divide column $i$ by $P_i=(M_i+M/r)/K$. A replaced $z_j$
now has norm at most $C\sqrt r\,t/L_t$, since before division
its $i$th coordinate has magnitude at most
$4M_i/((j-1)L_t)$. The last row has norm at most $C\sqrt r\,t$.
Each short generator of $V$ has scaled norm at most
$100rT^2/K\le\sqrt r/L_T$, using $L_T\le K^{1/10+o(1)}$.
Since $\sum_i P_i=2H$, Hadamard's inequality gives
\[
         \psi(n)-\log n\le\log|\Delta_t|
               \le b\log(CtH\sqrt r/b).
\]
The right side is at most $b(\log R+O(\log A))+O(r)$
by our assumption on $H$ and $b\log(r/b)\le r/e$.
Uniformly in $t$ and $r$, this gives
\[
 K/t-O(K/A)\le b(K/r)(1+O((\log A)/A))+O(r).
\]
Since $r\le 3K/A$, multiplying by $r/K$ turns the last error
into $O(r/A)$. Hence
\[
 \dim U_t\ \ge\
 h_t:=\max\left\{0,\left\lfloor
 \left(1-C_0\frac{\log A}{A}\right)\frac rt
          -C_0\frac rA-1\right\rfloor\right\}
\]
for a sufficiently large absolute $C_0$. Here we used
$\psi(n)-\log n\ge K/t-O(K/A)$ and
$\log R+O(\log A)\le(K/r)(1+O(\log A/A))$.

\paragraph{Combining the gains.}
Start with the short basis of $V$. For $t=T,T-1,\ldots,2$,
add independent rows $z_j$ at that scale until the current
rank is at least $h_t$, stopping as soon as this holds.
The current rows together with the available rows span a
space containing $U_t$, hence of dimension at least $h_t$.
This works even though the spaces $U_t$ need not be nested.
Finally include enough rows at $t=1$ to span $U_1$ together
with the rows already chosen, then append $(K-1)v_K$.
The resulting matrix has rank $a\le r$ and every nonzero
maximal minor $\Delta$ is a multiple of $N/K$.

For a row in position $i$ put
$\tau_i=\max(\{t:h_t\ge i\}\cup\{1\})$. The same replacements
and scaling bound its norm by $C\sqrt r\,\tau_i/L_{\tau_i}$.
Indeed, the targets $h_t$ are nondecreasing as $t$ decreases,
so a new row in position $i$ at scale $t\ge2$ has $\tau_i=t$.
The final rows have $\tau_i=1$. The bound also holds for the
initial short rows, since
$1/L_T\le\tau_i/L_{\tau_i}$. The total logarithmic saving is
\[
 \sum_i\log(L_{\tau_i}/\tau_i)=
 \sum_{t=2}^T h_t\Lambda(t)
  -\sum_{t=2}^T h_t\log(t/(t-1))
 \ge r\log T-O(r).
\]
Indeed the first sum is at least $r\log T-O(r)$ by the
estimate for $\sum\Lambda(t)/t$, since $\psi(T)=O(T)$,
$T\le r$ and $T\le A$. The second is $O(r)$ by $h_t\le r/t$.
Restoring the column factors gives
\[
 N/K\le|\Delta|\le
     (CH\sqrt r/a)^a T^{-r}\exp(O(r))
       \le \left(\frac{C' H}{\sqrt r\,T}\right)^r ,
\]
where $(r/a)^a\le e^{r/e}$ and $H\ge K-1$. Taking $r$th
roots proves the lower bound.

\subsection{Balancing integer counts}

We now construct a law for $2\le r\le K/A^{11}$.
For $r=1$ the uniform law suffices. We first give a sufficient
condition in terms of factors of $N$ and then choose the factors.

Factor $N=WD$ where $D=\prod_{i=1}^{r-1}d_i$, assigning each
maximal prime power as a whole. Put $D_i=D/d_i$.
Suppose we have integers $C_i\ge1$, $t_i$ and $b_i$ with
\begin{align}
 &W\ge 100 K C_i d_i,\qquad W\ge K^{21},\qquad
   0<b_i/d_i\le K^{-30},\qquad D_i t_i b_i\equiv1\pmod{d_i},
   \label{eq:fixed-data}\\
 & e_i(j)\equiv (N/d_i)t_i/j\pmod 1,\qquad
    |e_i(j)|\le C_i/K \quad(1\le j\le K).
   \label{eq:fixed-phases}
\end{align}
Use the centered representative for $e_i(j)$.
The integer label masses, in units of $1/N$, will be
\[
        a_i=b_iD_i\quad(1\le i<r),\qquad
        a_0=D-\sum_{i=1}^{r-1}a_i>0 .
\]
We call labels of mass $a_0$ heavy and the others light.

Set $L_i=10KC_i$. At a node with $j$ pages give page $x$
an integer $\ell_{xi}$ for each $i$. For each coordinate keep
these integers within one of one another and require
\[
           \sum_x \ell_{xi}=L_i-je_i(j).
\]
The right hand side is integral. With $z_{xi}=e_i(j)+\ell_{xi}$
use the following numbers of labels on that page:
\[
      X_x=W/j-\sum_i b_i z_{xi},\qquad
      Y_{xi}=X_x+d_i z_{xi}.
\]
Here $X_x$ counts heavy labels and $Y_{xi}$ counts labels
of mass $a_i$. These counts are integers. In fact $j\mid N$
gives $d_i e_i(j)\in\mathbb Z$, and
\[
   W-\sum_i b_i(N/d_i)t_i
     =W(1-\sum_i b_iD_it_i)\equiv0\pmod N.
\]
Their mass is $D(X_x+\sum_i b_i z_{xi})=N/j$.
Their totals are independent of the node:
\[
                  X=W-\sum_i b_iL_i,\qquad Y_i=X+d_iL_i .
\]
In particular $X\sim W$, $Y_i\le 2W$, and at the root
every count is positive since $|z_{xi}-L_i/K|\le1$.

When page $y$ leaves, distribute
$\ell_{yi}+je_i(j)-(j-1)e_i(j-1)$ additional integer units
among the survivors, separately for each $i$. This number
is nonnegative by $L_i/j\ge10C_i$ and \eqref{eq:fixed-phases}.
Repeatedly giving a unit to a current minimum preserves balance.
On every surviving page $\ell_{xi}$ has therefore increased by
a nonnegative integer, and
\[
 -2C_i/K\ \le\ z'_{xi}-z_{xi}\ \le\
                    2+L_i/[j(j-1)] .
\]
The upper bound follows by comparing each value with its mean.
By \eqref{eq:fixed-data},
$\sum_i b_i(2+L_i/[j(j-1)])=o(W/[j(j-1)])$.
The heavy count thus increases by $(1+o(1))W/[j(j-1)]$,
more than the possible loss $2d_iC_i/K$ in any light count.
Since all totals are fixed, the departing labels suffice
to make exactly these changes.

This gives a common deletion tree. In units of $a_0$ the total
mass is $L=N/a_0\sim W$ and the light labels have total
mass $L-X=O(rK^{-30}L)\le 2K^3\lfloor L/K^{20}\rfloor$. Apply Lemma~\ref{lem:complete} to the
light labels with $B_0=\lfloor L/K^{20}\rfloor$ and targets
$L/j$. Their loads differ from these targets by integers.
Split each new integer mass into unit labels that act together.
This uses exactly $X$ heavy labels and at most $2rW$ labels
in all. The distinguishing prefix in Section~\ref{sec:attainment}
keeps the policies distinct. This proves the desired upper
bound once we obtain $W=O(KR\min(r,A))$.

\subsection{Choosing the factors}

\paragraph{An initial partition.}
Use $r$ bins numbered $0,\ldots,r-1$. Bin zero will give $W$.
Write
\[
               m=\lceil A^9\rceil,\qquad
               q=\lceil 400A/\log A\rceil .
\]
Give each bin $m$ distinct primes from each of the two
intervals $(0.51K,0.60K)$ and $(0.80K,0.90K)$, with no
repetitions. This is possible since $rm=O(K/A^2)$.
Dividing $(0.67K,0.74K)$ into $O(q)$ intervals of endpoint
ratio at most $1+1/q$, choose one with $\gtrsim K/(Aq)$
primes. Reserve $q$ of these for bin zero.

Order all remaining maximal prime powers by increasing base
prime. Cut this list into consecutive segments so that after
adding the preassigned primes each bin has logarithmic mass
$\psi(K)/r+O(A)$. To do so round each cumulative cut down
to the preceding boundary between powers. Each rounding
costs at most $A$, and the preassigned mass in each bin is
$O(A^{10})=O(\psi(K)/(rA))$. The preassigned mass in all bins is $o(K)$. Thus powers with
base below $0.67K$ still have mass at least $(0.67-o(1))K$
and bin zero ends before that point. Thus all the other
$n\gtrsim K/(Aq)$ primes of the chosen interval are in
nonzero bins.

For $1\le i<r$ let $x_i$ be the smallest base in bin $i$,
$u_i=\max(3,\lceil K/x_i\rceil)$ and set
\[
 C_i=\min(K,u_iL_{u_i}),\qquad
 Z=\left(\prod_{i=1}^{r-1}10^4 C_i\right)^{1/r}.
\]
We claim $Z=O(T)$ for $T=\min(r,A)$. The indices $i<r/A$
contribute at most $r$ to $\sum_i\log C_i$. For $i\ge r/A$
the first $i$ segments have logarithmic mass at least
$(1-O(1/A))iK/r$. The mass of all powers up to base $x$
is at most $\vartheta(x)+O(\sqrt K A)$. Consequently the
first base in segment $i$ is at least $(1-O(1/A))iK/r$.
Including the preassigned primes therefore gives
\[
                u_i\le 3+(1+O(1/A))r/i.
\]
Over these indices $\sum_i\log u_i=O(r)$ by Stirling's
formula. Summing $\psi(u_i)$ in the other order gives
\[
 \sum_{i\ge r/A}\psi(u_i)
 \le O(r)+(1+O(1/A))r
        \sum_{4\le n\le O(T)}\frac{\Lambda(n)}{n-3}
 \le r\log T+O(r),
\]
as claimed.

\paragraph{Adjusting all products at once.}
The target products are
\[
                KRZ,\qquad RZ/(10^4 C_i)\quad(1\le i<r).
\]
Their product is $N$ and the current logarithmic errors
are $O(A)$ with sum zero. Exchange a high preassigned prime
from a bin with positive error for a low one from a bin
with negative error. This moves between $\log(4/3)$ and
$\log 2$ in logarithmic mass. First pair bins whose errors
both exceed $\log 2$ in magnitude. When only one sign still
has such bins, pair each with any bin of the other sign
until all errors are within $\log 2$. A bin crossing zero
in the second part is then within tolerance and need never
be used again. Each bin needs $O(A)$ exchanges, well within
the supply. All moved primes exceed $K/2$, so $u_i$ remains
an upper bound on $\lfloor K/p\rfloor$ for every prime $p$
in bin $i$.

Finally choose a uniform $q$-subset of the $n$ available primes
in the short interval and exchange them for the $q$ reserved
there in bin zero, one for one in increasing order.
This changes every product by a factor between $1/e$ and $e$.
Hence $W\asymp KRZ$ and $W/(KC_i d_i)\ge 10^4/(2e)^2>100$.
It remains to show that some choice of this exchange gives
the required residues.

\subsection{Making the light probabilities small}\label{sec:starsign}

Put $J_i=L_{u_i}$ if $C_i<K$, and $J_i=1$ otherwise.
For every maximal power $p^a$ in bin $i$ choose a sign
$\sigma_p$ and prescribe
\[
                 (N/d_i)t_i\equiv \sigma_p J_i\pmod {p^a}.
\]
The right hand side is a unit since $C_i<K$ implies
$u_i=O(A)$ and then $p\ge K/u_i>u_i$. Define
$b_i=(D_i t_i)^{-1}\bmod d_i$. These choices already give
\eqref{eq:fixed-phases}. Indeed, it suffices to consider
$C_i<K$ and $j$ not dividing $N/d_i$. Then $j=lp$ for a
single prime $p$ of bin $i$ and $l\le u_i$. Since $l$ divides
both $J_i$ and $N/d_i$, the congruence also holds modulo
$lp$. Thus $|e_i(j)|\le J_i/(lp)\le C_i/K$.

It remains to choose the signs so that $b_i/d_i$ is very
small. We record the elementary Fourier estimate we use.
For independent uniform signs, let
\[
            X=c+\sum_{p\in\mathcal P}\sigma_p c_p/p
                      \pmod 1 .
\]
Write $\|x\|$ for distance to the nearest integer. If for
each $1\le l\le K^{70}$ at least $m/4$ terms satisfy
$\|2lc_p/p\|\ge\delta=A^{-7/2}$, then $X$ can be placed
in any open arc of length $K^{-30}$. Indeed, the absolute
value of its $l$th Fourier coefficient is
\[
   \prod_p|\cos(2\pi l c_p/p)|
                    \le \exp(-\Omega(m\delta^2))
                    \le \exp(-\Omega(A^2)).
\]
Test against the triangular function of height one on the
arc, zero at the endpoints and outside. Its Fourier
coefficients have absolute values
$O(\min(K^{-30},K^{30}/l^2))$ by convolution of intervals.
Its mean is $K^{-30}/2$, and the contribution from frequencies
above $K^{70}$ is $O(K^{-40})$, so the expectation is positive.

In bin $i$ use the remaining preassigned primes in the two
outer intervals as $\mathcal P$ and fix every other sign.
The Chinese remainder theorem gives $b_i/d_i$ in the form
$X$ above, since $b_i\equiv\sigma_p W/J_i\bmod p$ and
\[
                  c_p\equiv W/(J_i(d_i/p))\pmod p .
\]
We show that the last random exchange makes the Fourier
estimate applicable in all bins simultaneously.

The $2m-O(A)$ test primes in each bin are fixed before the
random exchange. Fix $i,l$ and discard the $O(1)$ test primes dividing $l$.
Call a remaining test prime bad if $\|2lc_p/p\|<\delta$.
Of the $q$ exchanged primes coming out of the nonzero bins,
let $s$ come from bin $i$. Put $v=\max(s,q-s)$ and fix
the choice of the smaller class, breaking ties consistently.
Also specify which of the $q$ primes from bin zero enter
bin $i$; this costs at most $2^q$ possibilities.
If $P$ is the product of the $v$ free primes, the coefficient
$c_p$ equals a fixed unit modulo $p$ times
\[
      P^2\quad\text{if the free primes come from bin }i,
       \qquad P\quad\text{otherwise}.
\]
Indeed $W$ acquires $P$ in either case and $d_i$ loses $P$
only in the first case.

For any $v$ specified test primes to be bad, $P$ has at
most $O(\delta K)$ admissible residues modulo each. The
square map costs at most a factor of two. As $P\le K^v$
and the moduli exceed $K/2$, the Chinese remainder theorem
allows at most $(O(\delta K))^v$ such products, each specifying
its factors uniquely. If at least half the test primes are
bad, a uniform $v$-subset of them consists of bad primes with
probability at least $3^{-v}$, since $m\gg q$. Double counting,
then summing over $s$, bounds the probability of this event by
\[
 \sum_{s=0}^q
  \frac{2^q\,3^v \binom{n}{q-v}(O(\delta K))^v}
       {\binom{n}{q}}
 \le \exp(O(q))\big(O(\delta A q^2)\big)^{q/2}
 \le K^{-100+o(1)} .
\]
The denominator counts all original exchanges. We have
used no independence after specifying the smaller class.
Here $\binom{n}{q-v}/\binom{n}{q}\le(2q/n)^v$ and
$\delta A q^2=O(A^{-1/2}/(\log A)^2)$.
The bound permits a union over $rK^{70}$ choices of bin
and frequency. After fixing one successful exchange, choose
the signs separately in each bin to place $b_i/d_i$ in
$(0,K^{-30})$. This proves \eqref{eq:fixed-data} and completes
the proof of Theorem~\ref{th:fixed}.

\section{Why the two-probability constant oscillates}
\label{sec:oscillation}

We use the notation of Proposition~\ref{prop:shortfall}, in
particular $N=L_K$ and $\mathcal D_K(x)=\Delta_K-\mathcal P_K(x)$.
We first derive the oscillation of the prime product, then prove
the lower and upper bounds on the number of policies.

\paragraph{Why the sign changes matter.}
We have $\Delta_K=o(K/\log K)$ by the prime number theorem
with its classical error term \cite[Chapter~6]{MontgomeryVaughan}.
Also
\begin{equation}\label{eq:osc-sign}
        \Delta_K=\Omega_\pm(\sqrt K\log\log\log K).
\end{equation}
Indeed, set $E(x)=\psi(x)-x$ and $F(x)=\psi(x)/2-\psi(x/2)$.
Littlewood's theorem \cite[Theorem~15.11]{MontgomeryVaughan}
gives $E(x)=\Omega_\pm(\sqrt x\log\log\log x)$. Now
\[
        E(x)=2^{-m}E(2^m x)-\sum_{i=1}^m 2^{1-i}F(2^i x).
\]
The first term tends to zero for fixed $x$ by the prime
number theorem. A one-sided $o(\sqrt x\log\log\log x)$ bound
on $F$ would give the opposite one-sided bound on $E$,
since $\log\log\log(2^i x)\le\log\log\log x+O(i)$ for
large $x$ and $\sum_i (1+i)2^{-i/2}<\infty$. Finally
$F(x)=F(\lfloor x\rfloor)$ and $\Delta_K=-F(K)+O(\sqrt K)$,
since $\psi(x)-\vartheta(x)=O(\sqrt x)$. The unbounded
factor $\log\log\log K$ makes this prime-power error
negligible on the two subsequences.

It follows that the first implication at $x=1/3$ gives the
lower bound on the upper limit in Theorem~\ref{th:oscillation}.
If $\limsup c_K<2\sqrt{8/3}$, take a fixed $x<5/12$ with
$\limsup c_K<2\sqrt{1+4x}$. Necessarily
$\mathcal P_K(x)\ge\Delta_K-O(\log K)$ for all large $K$.
Together with \eqref{eq:osc-sign} this gives the stated
prime-pair consequence. Conversely, the prime-pair hypothesis
of Theorem~\ref{th:oscillation} gives
$\mathcal P_K(x)\gtrsim_x K/\log K$ for every fixed $x>1/3$
in our range. The second implication then applies, and we
let $x$ decrease to $1/3$.

\subsection{An integer sequence forced by the transfers}

Consider a law attaining the harmonic optimum with at most
two distinct positive probabilities and $M=O(\sqrt{KN})$
labels. Use a balanced deletion tree as in
Section~\ref{sec:pg-obstruction}. At every size $2\le j\le K$
we have a partition into $m_j=j(j-1)$ equal transfers.
If for each $j>K/2$ all its transfers have the same count
vector, each total count is divisible by every such $m_j$,
hence by $N$. This is impossible for large $K$. Two different
count vectors of equal mass force the ratio of the two
probabilities to be rational. Thus write them as $a/P,b/P$
with coprime integers $a>b>0$. If the total counts are $X,Y$,
respectively, then
\[
                  P=aX+bY,\qquad N\mid P.
\]
Two different representations at a step $j>K/2$ differ by
a nonzero multiple of $(b,-a)$, so $ab\le P/m_j$.
As $P\le aM$ and $a\ge N/M$, it follows that
$b=O(M/K^2)$ and $b/a=O(1/K)$. Put $\beta=Y/(aK)$.
In particular $\beta=O(1)$ and
\begin{equation}\label{eq:two-am}
 M=P/a+(1-b/a)Y\ge (2-o(1))\sqrt{\beta K P}.
\end{equation}

Choose the minimum number $y_K$ of light labels on a page at
the root. With $t_j$ the minimum light count in the chosen
partition into $m_j$ transfers, define
$y_{j-1}=y_j+t_j$. These are counts in representations of
mass $P/j$ at size $j$, obtained by adding one representation
per step. They need not occur on a single path.
Indeed $P/j+P/[j(j-1)]=P/(j-1)$, so the recursion adds
integer counts representing exactly the required next mass.
As $t_j\le Y/[j(j-1)]$, induction gives $0\le y_j\le Y/j$.
Set
\[
                         s_j=(Y-jy_j)/a.
\]
Coprimality gives the following integer constraints:
\begin{align}
 &s_j\in\mathbb Z,\quad 0\le s_j\le\beta K,\qquad
       j\mid X+bs_j,\quad j\mid Y-as_j,\label{eq:two-div}\\
 &0\le js_{j-1}-(j-1)s_j=(Y-m_jt_j)/a\le\beta K .
                                                   \label{eq:two-step}
\end{align}
Indeed, the heavy count $(P/j-by_j)/a$ is integral, so
$a\mid b(Y-jy_j)$, which gives $a\mid Y-jy_j$.
Multiplying the heavy count by $j$ gives $X+bs_j$.
Now $\gcd(i,j)$ divides both $a(s_i-s_j)$ and $b(s_i-s_j)$,
hence $s_i-s_j$.

\begin{lemma}\label{lem:shortage}
Fix $\epsilon>0$. Along any sequence with
$\beta\le 8/3-\epsilon$ we have $\beta\ge2-o(1)$.
If $1/3\le x\le 5/12$ and $\beta\le1+4x-\epsilon$, then
$\mathcal D_K(x)\le O_\epsilon(\log K)$.
\end{lemma}

\begin{proof}
We first find integers $\Gamma$ and $q$ such that the
deviations $f_j=s_j-\Gamma-qj$ are bounded on a fixed
upper fraction of the interval. We will use the divisibility
conditions to locate the nonzero deviations.

\paragraph{Finding a common intercept.}
For $j$ in a sufficiently short interval
$I=[(1-\eta)K,K]$ of fixed relative length, the integers
$s_{j-1}-s_j$ lie in three consecutive values. In fact
$s_j/j$ varies by at most
$\beta K(1/\lceil(1-\eta)K\rceil-1/K)$ there, by
\eqref{eq:two-step}. The differences lie between
$-s_j/j$ and $\beta K/j-s_j/j$, an overall interval of
length less than three for small enough $\eta$.
Subtract an integer slope so the steps are in $\{-1,0,1\}$,
and denote the adjusted values by $s'_j$.

Choose a fixed $\delta>0$ sufficiently small compared with
$\eta$, say $\delta<\eta/100$. If there are at least
$\delta K$ consecutive equal steps in $I$, write
$s_j=\Gamma+qj$ on that segment. Otherwise, for any integer
$d\in[\delta K,2\delta K]$, all $s'_j$ at multiples of $d$
in $I$ have one value $C_d$. Two successive such values
differ by a multiple of $d$, and a nonzero difference
would force $d$ equal steps. For $d,d+1$ in range there
are two consecutive positive integers $l$ with both $ld$
and $l(d+1)$ in $I$, since the interval of common multipliers
has length at least $\eta/(2\delta)-o(1)$. For either such
$l$ we have
\[
         l\mid C_{d+1}-C_d,\qquad |C_{d+1}-C_d|\le l .
\]
Thus all $C_d$ coincide. Take this value for $\Gamma$ and
the slope subtracted above for $q$.

In either case $|\Gamma|=O(K)$, $|q|=O(1)$, and $f_j=0$
somewhere in $I$. For every integer $l\le\delta K$ we have
$f_j=0$ at a multiple of $l$, by the long segment or by
choosing $d$ divisible by $l$. Consequently
\begin{equation}\label{eq:small-factor}
                l\mid j,\quad l\le\delta K
                         \quad\Longrightarrow\quad l\mid f_j .
\end{equation}

\paragraph{Bounded deviations.}
On $[\delta K,K]$ the successive changes of $f_j/j$ are
$O_\delta(1/K)$ by \eqref{eq:two-step}.
Fix a power of two $B>2/\delta$. At every odd multiple
of $B$ in the interval we have $j\mid f_j$, since $B$ and
$j/B$ are coprime and both at most $\delta K$. Thus $f_j/j$
is integral there. These positions are $2B$ apart, and one
is within $2B$ of a zero of $f$. Their integers must all be
zero, so $|f_j|=O_\delta(1)$ throughout the interval.
For any fixed $B'>1/\delta$ all multiples of $B'$ in the
interval also have $f_j=0$, since $j/B'\mid f_j$.

In particular there are two consecutive zeros in the interval
for large $K$, by taking consecutive integers divisible by
$B$ and $B+1$ respectively. Write $\gamma=\Gamma/K$. Thus
$0\le\gamma\le\beta$ and \eqref{eq:two-step} becomes
\begin{equation}\label{eq:difference-window}
  -\gamma K\le f_j+j(f_{j-1}-f_j)\le(\beta-\gamma)K.
\end{equation}

\paragraph{Steps near twice a prime.}
Take $\xi>0$ so small that
$(8/3-\epsilon)/(2/3-\xi)<4$. For $j\ge(2/3-\xi)K$
all steps $f_{j-1}-f_j$ lie in an integer interval
$[-a',b']$ with $a',b'\ge0$ and $a'+b'\le3$. Indeed
\eqref{eq:difference-window} gives this after using the
smallest $j$ and the uniform bound on $|f_j|$.
If either endpoint is zero the sequence is monotone,
and it vanishes between consecutive multiples of $B$.
Otherwise, in one direction a step has magnitude at most one
and in the other at most two.

We claim $|f_j|\le2$ throughout $[(2/3-\xi/2)K,K]$ except possibly
for $O_\epsilon(1)$ positions at the right endpoint.
To see this, start from the constant bound $|f_j|\le F$,
with $F$ an integer. Every multiple of $F+1$ is a zero by
\eqref{eq:small-factor}. A value of magnitude $F\ge3$
between successive such multiples would require distance
at least $F$ from one zero and at least $\lceil F/2\rceil$
from the other. Their sum exceeds $F+1$. Repeat with
$F-1$. The total loss at each end is at most
$\sum_{h=3}^F(h+1)=O_\epsilon(1)$, absorbed on the left by
the extra $\xi K/2$ positions.

For each prime $\delta K<p\le K/2$ take its largest
multiple $j=lp\le K$. Then $l\ge2$ and
$j>lK/(l+1)\ge2K/3$. Except for $O_\epsilon(1)$ primes
for which $j$ or $j+1$ is too close to $K$, \eqref{eq:small-factor}
forces $f_j=0$ unless $l=2$ and $f_{2p}=\pm2$. The number
of exceptions is bounded because $l\le1/\delta$ and each
endpoint index has at most one candidate $p$ for each $l$.
In the latter case at least one neighbor has nonzero
deviation, since the two directions cannot both admit a
step of size two. Such a neighbor is odd and must be prime.
Indeed a composite odd integer has a divisor between three
and $\sqrt K$ and hence deviation zero. One of the neighbors
is divisible by three and has deviation zero, so the other
is prime and a step of magnitude two is necessary. Therefore
\begin{equation}\label{eq:paired}
     K/3<p\le K/2,\quad 2p-1\text{ or }2p+1\text{ prime},
     \qquad 4p\le K\max(\gamma,\beta-\gamma)+O(1).
\end{equation}

\paragraph{Counting the forced factors.}
Only $o(K/\log K)$ primes satisfy the pair condition. For
either sign, exclude divisibility of $2p\pm1$ by each odd
prime $s$ in a fixed finite set. The prime number theorem
in fixed progressions \cite[Chapter~11]{MontgomeryVaughan}
bounds the limiting fraction by
$\prod_s(1-1/(s-1))$, which can be made arbitrarily small.

We have $0<X+b\Gamma\le X+bY/a\le M$.
By \eqref{eq:two-div} this integer is divisible by
every $j$ with $f_j=0$. Its logarithm
is therefore at least $K/2-o(K)$ from primes up to $K/2$,
using \eqref{eq:small-factor} for primes at most $\delta K$.
If $\min(\gamma,\beta-\gamma)\le1-\eta'$ for some fixed
$0<\eta'<1/2$, the steps on $[(1-\eta'/2)K,K]$ have only
one sign by \eqref{eq:difference-window}. Apart from
constantly many endpoint positions they must vanish,
as must $f_j$. These extra primes above $K/2$ would add
$(\eta'/2+o(1))K$ to the logarithm, contradicting
$\log(X+b\Gamma)\le\psi(K)/2+O(\log K)$.
Hence $\min(\gamma,\beta-\gamma)\ge1-o(1)$.

This proves the first assertion. If $\beta\le1+4x-\epsilon$,
then $\max(\gamma,\beta-\gamma)\le4x-\epsilon+o(1)$.
By \eqref{eq:paired}, apart from the bounded number of
endpoint exceptions, every missing prime at most $K/2$
contributes to $\mathcal P_K(x)$. Every maximal prime
power $Q=p^a$ with $a\ge2$ also divides $X+b\Gamma$.
For $Q\le\delta K$ use \eqref{eq:small-factor} and
\eqref{eq:two-div} at $Q$. Otherwise the divisor
$p^{\lfloor a/2\rfloor}$ lies between $Q^{1/3}$ and
$\sqrt K$. By \eqref{eq:small-factor} it divides $f_Q$,
so $f_Q=0$ for large $K$. We have proved
\[
  \tfrac12\psi(K)+\mathcal D_K(x)-O_\epsilon(\log K)
    \le \log(X+b\Gamma)\le\tfrac12\psi(K)+O(\log K),
\]
as required.
\end{proof}

If $c_K\le 2\sqrt2-\tau$ infinitely often for a fixed
$\tau>0$, then \eqref{eq:two-am} and $P\ge N$ give
$\beta\le 2-\epsilon$ there for some fixed $\epsilon>0$
and large $K$, a contradiction. Likewise, if
$c_K\le 2\sqrt{1+4x}-\tau$, then
$\beta\le 1+4x-\epsilon$ for some fixed $\epsilon>0$.
This proves the first implication of
Proposition~\ref{prop:shortfall}.

\subsection{Constructing the two probabilities}

We give a single construction with three choices of primes.
Write $A=\log K$ and fix $0<\eta<1/100$. Start with all
primes in $(K/2,K]$. We consider the following cases.
\begin{enumerate}
\item[(i)] If $\Delta_K\le-300A$, use only these primes.
\item[(ii)] For arbitrary $K$, also allow primes in
$(K/3,(1/3+\eta)K]$.
\item[(iii)] If $\mathcal D_K(x)\le-300A$, allow the additional
primes counted by $\mathcal P_K(x)$.
\end{enumerate}
In (ii) and (iii), add just enough allowed primes, if needed,
to make the log product at least $\tfrac12\log N+300A$.
There are enough by the prime number theorem in (ii) and by
the hypothesis in (iii). In each case the excess over
$\tfrac12\log N$ is $o(K)$. Greedily remove primes from
$(0.90K,0.98K)$ until this excess lies in $[300A,301A]$.
The available log product is of order $K$, and each removal
costs less than $A$. We will also remove exactly $q=300$
primes from $(0.85K,0.89K)$. For the final product $d$ and
$W=N/d$ we then have
\begin{equation}\label{eq:range-d}
                     1\le d/\sqrt N\le 0.85^{-q} K .
\end{equation}

\paragraph{Prescribing the changes in the counts.}
Define integers $f_j$ for $1\le j\le K$. Give each retained
upper-half prime value $+1$, allowing either sign on the
test primes in $(0.52K,0.60K)$. In (ii) give each added prime
$p$ and its double the value $2$. In (iii) do the same if
$2p+1$ is prime. If $2p-1$ is prime, instead put
$f_p=f_{2p}=-2$ and $f_{2p-1}=-1$. Exactly one of the two
neighbors can be prime in (iii), since one is divisible by
three. Assign zero everywhere else.

Put $Z_j=jf_{j-1}-(j-1)f_j$ for $2\le j\le K$. Then
$-g_0K-O(1)\le Z_j\le l_0 K+O(1)$, where
\[
\begin{array}{c|cc}
 &g_0&l_0\\\hline
 {\rm (i)} & 1 & 1\\
 {\rm (ii)}& 4/3+4\eta & 4/3+4\eta\\
 {\rm (iii)}&4x & 1
\end{array}
\]
Indeed, an isolated nonzero $f_p$ costs at most $(p+1)|f_p|$
in either direction. At $2p$ in (ii) the neighboring values
are zero or one, so the cost is at most $4p+O(1)$.
In (iii), the two possible local sequences, including the
zeros on either side, give
\[
\begin{array}{c|c|c}
 & f\ \text{in order} & Z\ \text{on the three transitions}\\\hline
 2p+1\ \text{prime}&(0,2,1,0)&(-4p+2,\,2p+2,\,2p+2)\\
 2p-1\ \text{prime}&(0,-1,-2,0)&(2p-2,\,2p-2,\,-4p-2).
\end{array}
\]
The first row starts at $2p-1$ and the second at $2p-2$.
Both put the large change on the negative side. Distinct
centers $2p$ are at least four apart, leaving a zero between
the nonzero runs. All their neighbors are below $0.85K$ and
above $0.60K$ for large $K$.

\paragraph{Choosing the signs.}
For any retained set choose $t$ modulo $d$ by requiring
$Wt\equiv f_p\bmod p$ at every prime $p\mid d$. This makes
$t$ a unit. In fact
\begin{equation}\label{eq:two-target}
                    Wt\equiv f_j\pmod j\quad(1\le j\le K).
\end{equation}
For $j=2p$ with $p$ added, use $2\mid W$ and $f_{2p}=f_p$
even. Every remaining index without a prescribed prime
factor divides $W$.

Write $z=t^{-1}\bmod d$ in $[0,d)$. There is a choice of
the last $q$ removals for which we can put $z/d$ in
\emph{any} open interval of length $K^{-30}$ in $[0,1]$
by varying the test signs. To see this, remove a uniform
$q$-subset of the primes in $(0.85K,0.89K)$, of product $P'$.
For each test prime $p$ the coefficient of its sign in the
Chinese remainder expansion of $z/d$ is $c_p/p$, with
\[
                   c_p\equiv W/(d/p)\pmod p .
\]
Thus $c_p$ equals a fixed unit times $(P')^2$ modulo $p$.
For $1\le l\le K^{70}$ omit the $O(1)$ test primes dividing
$l$. At any specified $q$ of the others the conditions
$\|2lc_p/p\|<K^{-1/3}$ allow at most $(O(K^{2/3}))^q$
products $P'\le K^q$ by the Chinese remainder theorem.
The product of the moduli exceeds $(0.52K)^q$, so each
residue class accounts for at most $1+0.52^{-q}$ candidates.
There are $K^{q-o(1)}$ possible products. If half the
eligible test primes fail the distance test, a random
$q$-subset of eligible test primes fails
throughout with probability at least $3^{-q}$. Thus the
failure probability at frequency $l$ is at most
$K^{-100+o(1)}$. Fix a removal working at every frequency.
The independent signs now give Fourier coefficients of
magnitude at most $\exp(-\Omega(K^{1/3}/A))$ up to
$K^{70}$. The triangular test in
Appendix~\ref{sec:starsign} supplies the desired conclusion
for every such interval, since translating the triangular
test does not change the magnitudes of its Fourier coefficients.

\paragraph{Implementing the counts.}
Fix $g>g_0$ and $\lambda>l_0$. Write $\rho=(g_0+l_0)/g_0$.
Now that $d$ is fixed put
\[
 U=d\sqrt{\frac{gK}{\rho N}},\qquad h=\lfloor\sqrt U\rfloor,
 \qquad u=h^2,\qquad v=h\lfloor\rho h\rfloor+1 .
\]
By \eqref{eq:range-d}, $U\gtrsim\sqrt K$ and $U=O(K^{3/2})$.
Thus $u,v$ are coprime, $u\sim U$, $v/u\to\rho$ and
$d\sim\sqrt{uvN/(gK)}$. Choose $0<w<v$ with $uw\equiv-1\bmod v$.
Select the test signs to make $0<\delta=z/d-w/v<K^{-30}$.
This interval fits since $v=O(K^{3/2})$.
Put
\[
 b=vz-wd,\qquad a=(d-ub)/v,\qquad L=\lceil\lambda K\rceil.
\]
Then $a=((1+uw)/v)d-uz$ is integral and $bt\equiv v$,
$at\equiv-u\bmod d$. Any common divisor of $a,b$ divides
$d=va+ub$ and therefore divides both $u$ and $v$. Thus
$\gcd(a,b)=1$. Since $b=vd\delta$, $a=(d/v)(1-uv\delta)$
and $uv\delta=o(1)$, we have
\[
       b/a=\frac{v^2\delta}{1-uv\delta}=O(K^{-27}),\qquad
       a\sim d/v,\qquad uW/a\sim gK,\qquad vW/a\sim\rho gK.
\]
Use label masses $a,b$ with total mass $N$.
At size $j$ balance integers $\ell_x$ over the pages $x$,
within one of each other, of sum $L-f_j$. Assign counts
\begin{equation}\label{eq:two-counts}
       X_x=(vW-b f_j)/j-b\ell_x,\qquad
       Y_x=(uW+a f_j)/j+a\ell_x .
\end{equation}
Indeed, \eqref{eq:two-target} and $j\mid Wd$ give
$bf_j\equiv bWt\equiv vW$ and $af_j\equiv aWt\equiv-uW$
modulo $j$. Thus both counts are integral. Their mass is
$N/j$. The totals are $vW-bL$ and $uW+aL$.

When page $y$ is deleted, distribute
$\ell_y+f_j-f_{j-1}$ extra units to current minima.
This number is nonnegative since
$L\ge Z_j$ implies $\lfloor(L-f_j)/j\rfloor\ge f_{j-1}-f_j$.
For a survivor with increment $s\ge0$ in $\ell_x$, the
light count increases by
\[
                  (uW+aZ_j)/[j(j-1)]+as\ge0
\]
since $g>g_0$. The heavy increment is
$(vW-bZ_j)/[j(j-1)]-bs\ge\Omega(a/K)-O(bK)>0$,
since $s=O(K)$. Both counts are positive at the root.
This realizes all deletions.

In units of $a$ the total mass $L'=N/a$ is exponential
and the light mass is $O(K^{-27}L')$. As in
Appendix~\ref{sec:fixed}, use Lemma~\ref{lem:complete}
with $B_0=\lfloor L'/K^{20}\rfloor$.
Split each added positive integer mass into unit labels
that follow the same policy. Thus the
number of heavy labels is exactly $L'-(b/a)(uW+aL)=vW-bL$.
Use the prefix in Section~\ref{sec:attainment} to distinguish
the policies. This gives the same count on every universe.

Finally $N/a\sim\sqrt{\rho g}\sqrt{KN}$, so
\[
                c_K\le\sqrt{\rho g}+
                  \frac{g+\lambda}{\sqrt{\rho g}}+o(1).
\]
Letting $g,\lambda$ decrease to $g_0,l_0$ gives $2\sqrt{g_0+l_0}$
as an upper bound on the limit superior in each case.
Cases (i) and (iii) finish Proposition~\ref{prop:shortfall}.
Together with \eqref{eq:osc-sign}, case (i) attains the
lower limit. Letting $\eta\downarrow0$ in (ii) gives the
unconditional upper bound $2\sqrt{8/3}$. This completes the
proof of Theorem~\ref{th:oscillation}.

\section*{Disclosure on AI Use}
The authors used AI tools including ChatGPT, Kimi, and Step
to explore ideas, develop and review proofs, search the literature,
perform computational checks, and draft and revise the manuscript.

\end{document}